# Complex Structural Evolution and Compressibility of $\beta$-$Cu_2V_2O_7$ under Pressure

Benedito Donizeti Botan-Neto[1], Gaston Garbarino[2], João Elias Figueiredo Soares Rodrigues[2], Robin Turnbull[1], Alfonso Muñoz[3], and Daniel Errandonea[1.*]

[1]Departamento de Física Aplicada-ICMUV, Universitat de València, MALTA Consolider Team, 46100 Valencia, Spain

[2]European Synchrotron Radiation Facility, Grenoble 38043, France

[3]Departamento de Física, MALTA Consolider Team, Universidad de La Laguna, E-38200 San Cristóbal de La Laguna, Tenerife, Spain

*Corresponding author: daniel.errandonea@uv.es

**ABSTRACT:** The structural response of $\beta$-$Cu_2V_2O_7$ to compression was investigated by synchrotron single-crystal X-ray diffraction up to 12.6 GPa using helium as a highly hydrostatic pressure-transmitting medium and complemented by density-functional theory calculations. Compared with previous studies using 4:1 methanol-ethanol, the present experiments reveal a different pressure-induced structural evolution and significantly lower compressibility. Instead of the previously reported $\beta \rightarrow \gamma$ transition, $\beta$-$Cu_2V_2O_7$ transforms from monoclinic $\beta$ ($C2/c$) to a previously unreported monoclinic $\beta'$ ($C2/m$) phase at 0.3 GPa, followed by two triclinic polymorphs, $\gamma'$ ($P\bar{1}$) at 3.3 GPa and $\gamma''$ ($P\bar{1}$) at 8.4 GPa. These transitions involve increased Cu and V coordination numbers, substantial volume collapses, and enhanced framework connectivity. Accordingly, the bulk modulus increases from 54 GPa for the $\beta$ phase to approximately 103 GPa for the highest-pressure polymorph. Experimental equations of state agree closely with ab initio calculations, which further show that the competing polymorphs have small enthalpy differences, helping to explain the complex pressure-induced polymorphism. Differences between the present and the previously reported structural sequences are discussed in terms of the possible effects of experimental and intrinsic factors, although the available data do not stablish a specific origin for the discrepancy.

# INTRODUCTION

Understanding how complex oxides respond to compression is essential for elucidating the relationship between crystal structure, chemical bonding, coordination environment, and physical properties under extreme conditions.[1] Pressure provides a powerful means of modifying interatomic distances and coordination geometries, often inducing structural transformations that cannot be achieved through conventional chemical substitution.[2] In transition-metal oxides, these transformations can involve changes in cation coordination, polyhedral connectivity, and framework topology, leading to a rich variety of pressure-induced polymorphs.[3, 4] For instance, $Zn_2V_2O_7$ undergoes three phase transitions at 0.7, 3.0, and 10.8 GPa.[4] The identification and characterization of such phases are therefore important for establishing the structural mechanisms governing the response of complex oxides to compression.

Copper vanadate compounds constitute an interesting family in this context because their structures contain interconnected Cu- and V-based coordination polyhedra whose relative arrangement can be substantially modified under pressure.[5, 6] Among them, $\beta$-$Cu_2V_2O_7$ crystallizes at ambient conditions in a monoclinic structure with *C*2/*c* symmetry and exhibits a three-dimensional framework built from Cu- and V-based coordination units.[7] The structural flexibility of this framework provides the possibility for pressure-induced changes in coordination and connectivity, making $\beta$-$Cu_2V_2O_7$ a suitable system for investigating complex polymorphism under compression. Its crystal structure is represented in Figure 1(a). It is formed by square-pyramidal $CuO_5$ units that share edges to form one-dimensional chains along the *ab*-plane diagonals.[7] These chains are interconnected by $V_2O_7$ pyrovanadate dimers, each consisting of two corner-sharing $VO_4$ tetrahedra with the V–V direction parallel to the *a*-axis, forming a layered framework with pronounced structural anisotropy.[7]

Previous high-pressure (HP) studies of $\beta$-$Cu_2V_2O_7$ using synchrotron X-ray diffraction (XRD) and a laboratory diffractometer, and a 4:1 methanol–ethanol (ME) mixture as pressure-transmitting medium (PTM), reported a pressure-induced transformation from the ambient-pressure $\beta$ phase to a HP $\gamma$ phase.[6] However, these measurements were limited to 3.6 GPa, leaving the structural evolution of $\beta$-$Cu_2V_2O_7$ at higher pressures unexplored. Further pressure-induced transformations can reasonably be anticipated based on the Jahn-Teller distortion in $\beta$-$Cu_2V_2O_7$ driven by the $d^9$ electronic configuration of the $Cu^{2+}$ ion[8] and the behavior of the structurally related iron vanadate, which undergoes two structural changes upon compression in the pressure range below 5 GPa.[9] This and the three transitions induced by pressure in $Zn_2V_2O_7$ below 10 GPa,[4] raise the question of whether $\beta$-$Cu_2V_2O_7$ may likewise exhibit additional HP polymorphs beyond the pressure range investigated previously.

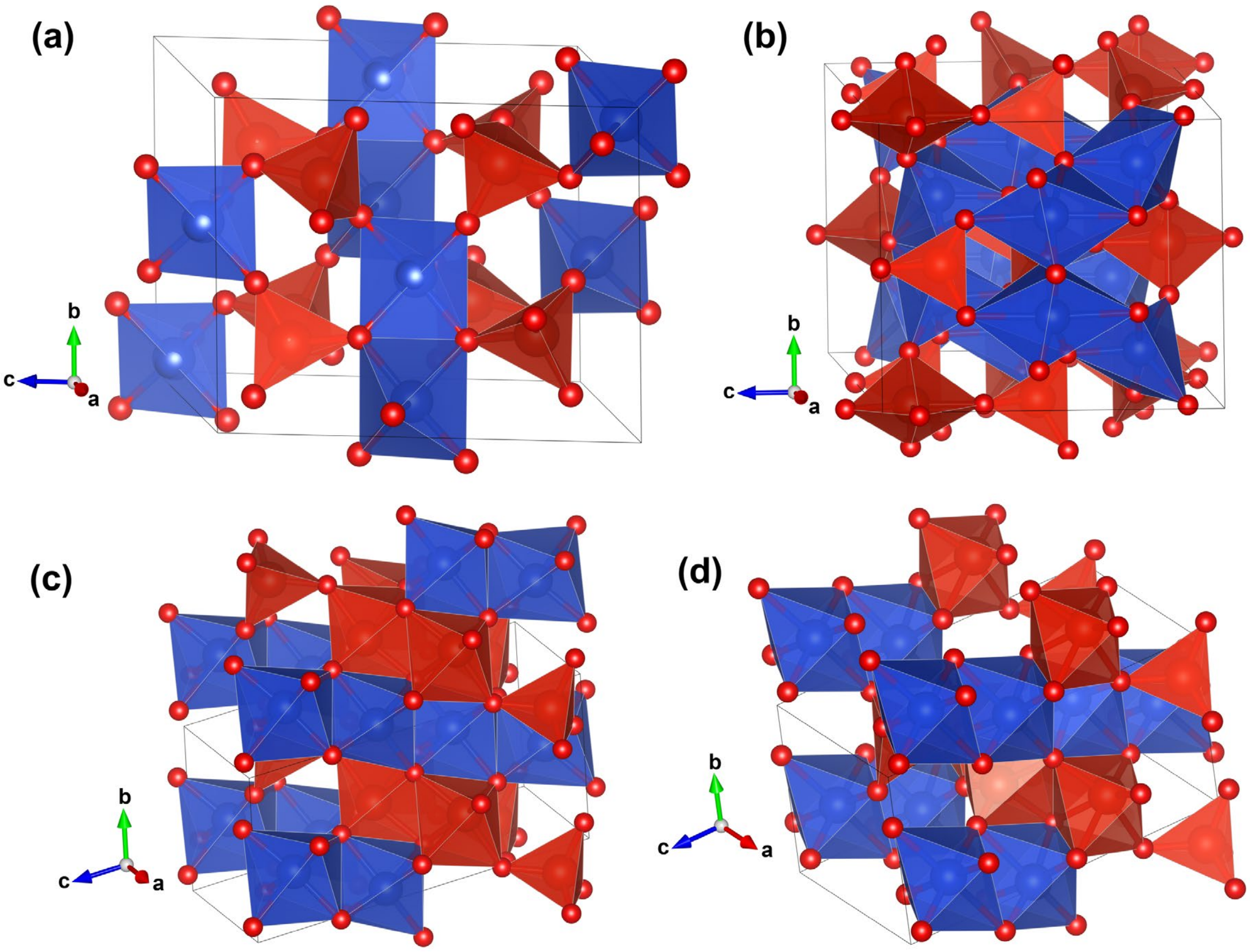

**Figure 1:** Crystal structures of the $Cu_2V_2O_7$ polymorphs reported in this work: (a) $\beta$, (b) $\beta'$, (c) $\gamma'$, and (d) $\gamma''$. The Cu and V atoms adopt different coordination polyhedra depending on the polymorph. Copper coordination polyhedra are shown in blue, and vanadium coordination polyhedra are shown in red; oxygen atoms are represented by red spheres.

Moreover, the possibility of several closely competing structures is particularly relevant in complex oxides like vanadates, where relatively small differences in enthalpy can result in different transformation pathways depending on the experimental conditions.[10] Establishing the sequence of transformations over an extended pressure range is therefore important for determining the HP structural landscape of $\beta$-$Cu_2V_2O_7$.

In the present work, we investigate the structural evolution of $\beta$-$Cu_2V_2O_7$ under compression up to 12.6 GPa using synchrotron single-crystal XRD with helium (He) as the PTM, complemented by density-functional theory (DFT) calculations. The experiments reveal a complex sequence of pressure-induced transformations involving four distinct polymorphs. The monoclinic $\beta$ phase transforms at low pressure to a previously unreported monoclinic $\beta'$ phase, followed at higher pressures by two distinct triclinic polymorphs, $\gamma'$ and $\gamma''$. More specifically, $\beta$-$Cu_2V_2O_7$ follows the sequence $\beta$ ($C2/c$) → monoclinic $\beta'$ ($C2/m$) at 0.3 GPa → triclinic $\gamma'$ ($P\bar{1}$) at 3.3 GPa → triclinic $\gamma''$ ($P\bar{1}$) at 8.4 GPa. These transformations are accompanied by changes in the coordination environments of both Cu and V, volume discontinuities, and progressive increases in framework connectivity. To facilitate the discussion that follows, Figure 2 provides a schematic overview of the pressure-induced phase-transition pathways of $\beta$-$Cu_2V_2O_7$. The two triclinic HP phases here reported differ substantially from the previously reported triclinic $\gamma$ phase. None of the three HP structures here identified have been previously reported. The structural frameworks of $\beta'$-$Cu_2V_2O_7$, $\gamma'$-$Cu_2V_2O_7$, and $\gamma''$-$Cu_2V_2O_7$ differ markedly from those of the already known polymorphs of $Cu_2V_2O_7$: $\alpha$- ($Fdd2$),[11] $\beta$- ($C2/c$),[7] $\gamma$- ($P\bar{1}$),[12] and $\delta$- ($P2_1/n$).[13]

Our experimental study is complemented by ab initio calculations, which allow the relative stability of the observed polymorphs and their structural relationships to be examined. The calculated enthalpies indicate that several competing structures are separated by relatively small energy differences, providing a framework for understanding the rich pressure-induced polymorphism observed experimentally. The structural sequence obtained in the present study differs from that reported previously using a 4:1 methanol-ethanol PTM.[6] We discuss the possible contributions of experimental conditions and intrinsic factors to the different structural pathways, while recognizing that the available data do not allow the discrepancy to be attributed definitively to any single factor. Together, the experimental and theoretical results provide a more comprehensive picture of the pressure-induced polymorphism and mechanical response of $\beta$-$Cu_2V_2O_7$.

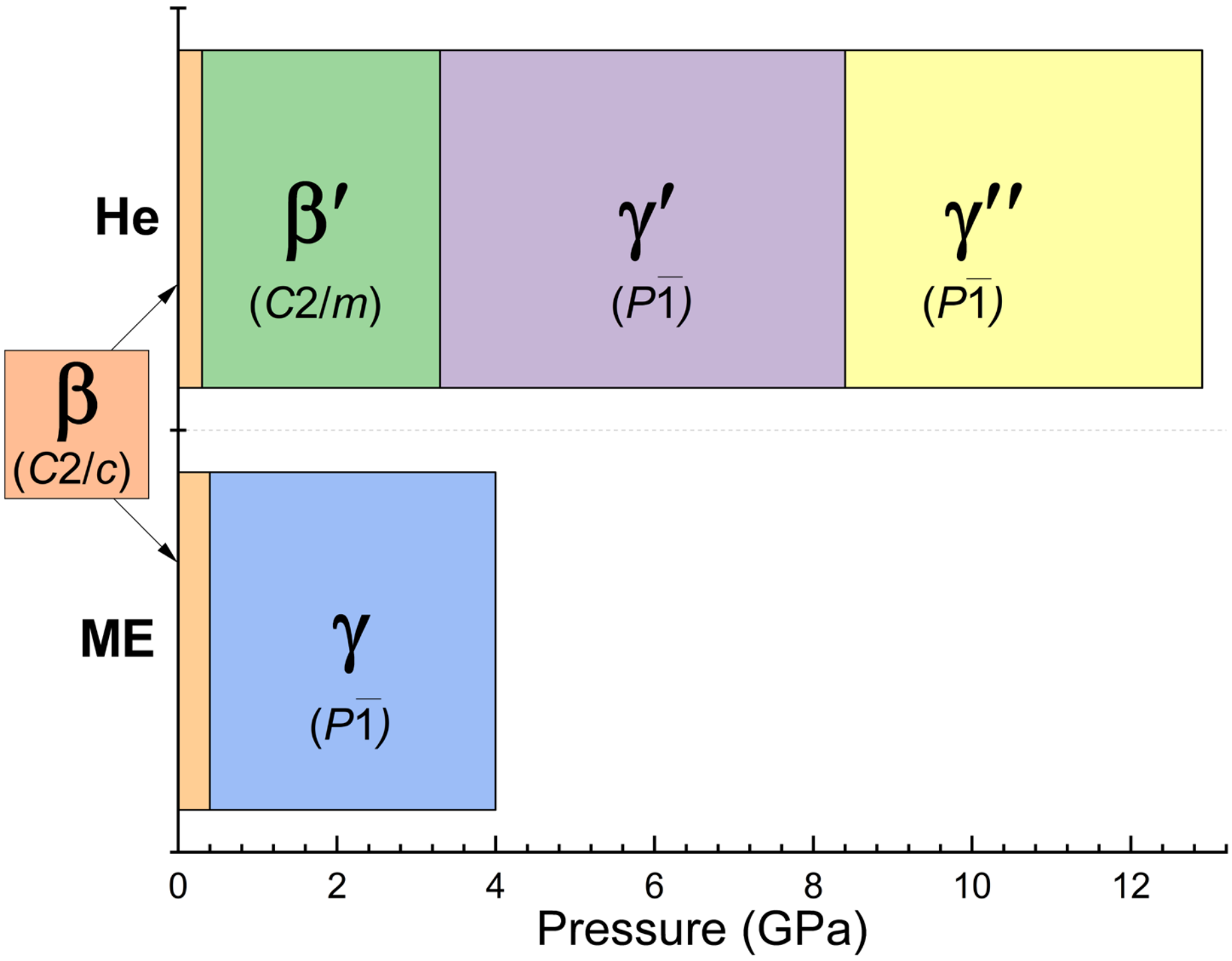

**Figure 2:** Schematic comparison of the pressure-induced phase-transition pathways of $\beta$-$Cu_2V_2O_7$ obtained from present and previous experiments. Here, using He as PTM, $\beta$-$Cu_2V_2O_7$ transforms through the sequence $\beta$ ($C2/c$) → $\beta'$ ($C2/m$) → $\gamma'$ ($P\overline{1}$) → $\gamma''$ ($P\overline{1}$). In contrast, in the previous study, using 4:1 ME PTM, compression leads to the $\beta$ → $\gamma$ ($P\overline{1}$) transformation.

## METHODS

### Safety Statement

All experimental procedures, characterization techniques, and sample handling described in this work were conducted in accordance with standard laboratory safety protocols and present no significant or unusual safety hazards. Diamond-anvil cell (DAC) operation, gas-loading procedures, and synchrotron XRD experiments were carried out following the European Synchrotron Radiation Facility (ESRF) protocols.

## Experimental details

High-pressure single-crystal X-ray diffraction (SC-XRD) was carried out at the ID15B beamline[14] at the ESRF. A monochromatic X-ray beam ($\lambda$ = 0.4097 Å) was focused to a spot size of approximately $1.5 \times 1.5$ $\mu m^2$ (FWHM) at the sample position. Diffraction patterns were collected using a Dectris CdTe Eiger2 9M detector positioned 180 mm from the sample. A membrane-type LeToullec DAC with diamond culets of 600 μm was employed. Five single crystals of $Cu_2V_2O_7$ with a thickness of about 20 μm were loaded into a 300 μm diameter hole in a stainless-steel gasket pre-indented to a thickness of 90 μm. We pay special attention to avoid bridging the sample between diamonds to guarantee hydrostatic conditions.

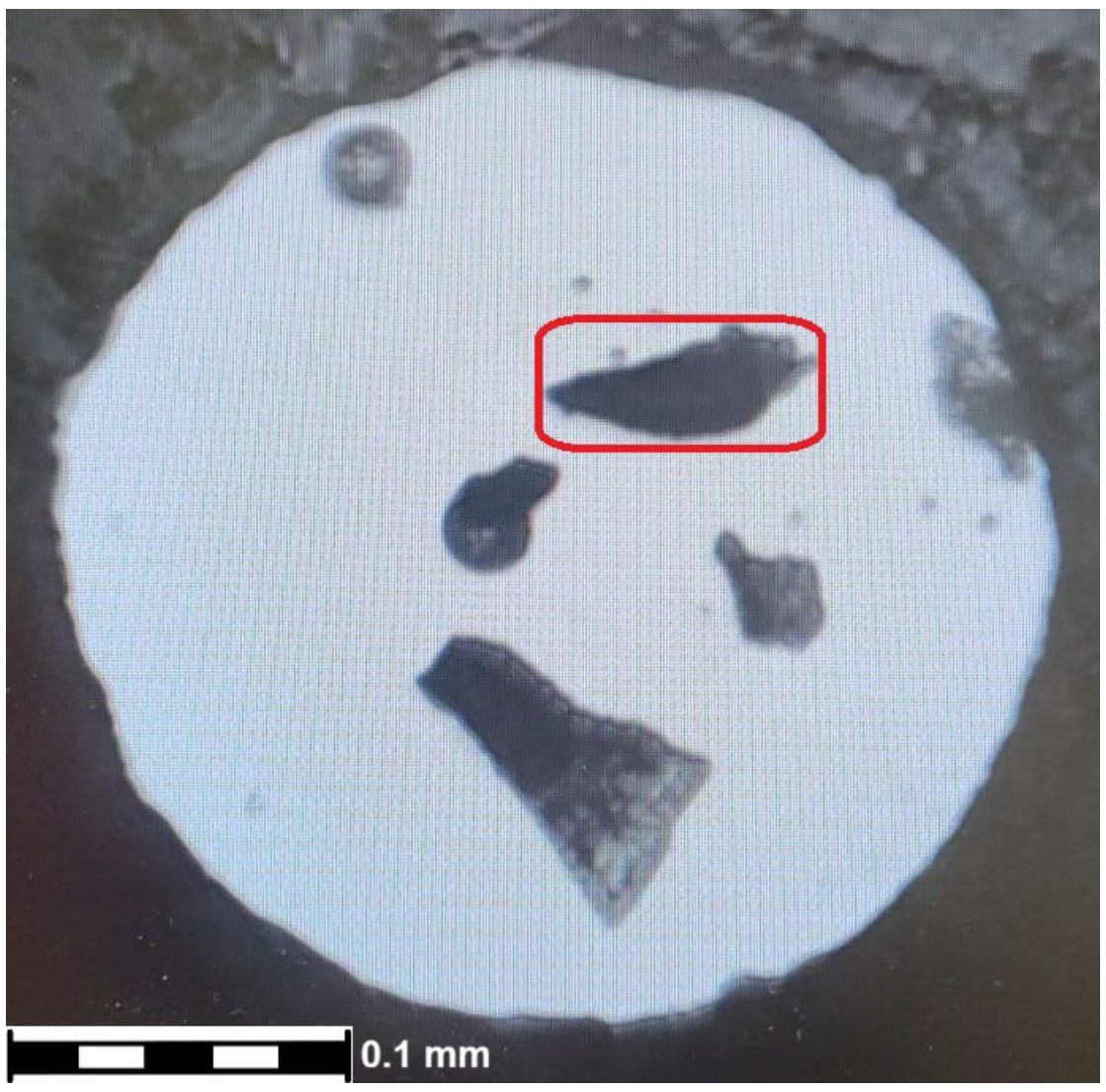

**Figure 3:** Image of $\beta$-$Cu_2V_2O_7$ crystals loaded into the diamond-anvil cell. Two ruby spheres are visible: one at the top and the other near the center of the cell. Five $Cu_2V_2O_7$ crystals were loaded, and the two largest crystals were used for the XRD experiments, yielding consistent results. The pressure was determined using the ruby sphere closest to the samples. The scale bar indicates the length scale. In this work we present the results from the crystal enclosed by a red rectangle.

Figure 3 shows an image of the crystals loaded into the DAC. The crystals were cut from the same single crystal used to obtain the specimen studied previously by Turnbull *et al.*[6]. Two ruby chips were placed in the sample chamber for pressure determination by the ruby fluorescence method using the IPPS-Ruby 2000 pressure scale.[15] After testing the signal from the different crystals, we selected the two larger crystals located near the center of the pressure chamber for the experiments. At each pressure, both crystals were measured, yielding consistent results. The results reported in this manuscript are those obtained from the crystal surrounded with a red rectangle. The pressure was always determined using the ruby located closest to the crystals used for XRD, corresponding to the ruby positioned near the center of the pressure chamber shown in Figure 3. Pressure was determined with an accuracy of 0.05 GPa. Helium (He) was used as the PTM providing a hydrostatic environment in the pressure range of the study.[16]

During data collection, the sample was rotated by ±38° around one vertical axis perpendicular to the incident beam and parallel to the detector surface, and diffraction frames were recorded in 0.5° steps with an acquisition time of 0.5 s per frame. Detector-to-sample distances were calibrated using silicon powder standard with the DIOPTAS software.[17] The diffractometer and detector geometry were further calibrated using a single crystal of vanadinite ($Pb_5(VO_4)_3Cl$). Reflections were indexed and integrated with $CrysAlis^{Pro}$ software (version 171.44.152a).[18] The subsequent structural solution and refinement were carried out by Olex2,[19] which used SHELXT[20] and SHELXL[21] for crystal structure determination and refinement, respectively. The crystal structure was refined for each pressure, using previous results as starting points, against $F^2$ by full-matrix least-squares refinement. Reflection indexing was performed using a tolerance of 0.05. Structure solution was carried out using data extending to a minimum resolution of 0.7 Å. For both monoclinic polymorphs, all atoms were refined anisotropically. In contrast, for the triclinic polymorphs, only the Cu and V atoms were refined anisotropically, whereas the O atoms were refined isotropically. Owing to the metallic body of the DAC, the experimental datasets exhibited incomplete reciprocal-space coverage. Consequently, isotropic refinement of the O atoms in the triclinic polymorphs was adopted to maintain a reasonable data-to-parameter ratio.

## DFT calculations

*Ab-initio* calculations were performed at 0 K within the framework of DFT[22] using the Vienna ab initio Simulation Package (VASP).[23] The projector augmented-wave (PAW) method[24] was employed with a plane-wave cutoff energy of 540 eV, which was verified to provide converged results based on the convergence tests shown in Figure S1 in the SI. Brillouin zone integrations were performed using

Monkhorst–Pack[25] k-point meshes of 6 x 6 x 4 for the $\beta$ and $\beta$’ structures and 6 x 4 x 4 for the $\gamma$, $\gamma$’, and $\gamma$’’ structures. The exchange-correlation functional was described using the generalized gradient approximation (GGA) with the Armiento–Mattsson (AM05) functional.[26] Strong electronic correlations of the Cu 3d states were treated using the Dudarev formulation of the DFT+U approach,[27] in which only the effective Hubbard parameter $U_{eff} = U - J$ enters the calculation. Here, U denotes the on-site Coulomb interaction and J the Hund's exchange parameter. We used Ueff = 6.5 eV, following Ref. 28. Structural relaxations were performed by optimizing both lattice parameters and atomic positions at fixed volumes until residual forces were below 3 meV $Å^{-1}$ and deviations of the stress tensor from hydrostatic conditions were below 0.1 GPa. The resulting volume–energy–pressure data were fitted using a third-order Birch–Murnaghan equation of state (EoS)[29] to determine the equilibrium volume, bulk modulus, and its pressure derivative. Since $\beta$-$Cu_2V_2O_7$ exhibits magnetic ordering[30] we considered ferromagnetic (FM), antiferromagnetic (AFM), and non-magnetic (NM) configurations in our calculations. For all structures investigated, the AFM configuration (corresponding to a +-+- spin arrangement) was found to have the lowest enthalpy among the different magnetic configurations. Therefore, all results presented in this study correspond to the antiferromagnetic ground-state configuration. The reliability of the present calculations is supported primarily by their agreement with experimental structural and phase-transition data. The elastic constants were calculated using the method developed by Le Page[31]. The phonon dispersion was calculated using a 2 × 2 × 2 supercell relative to the conventional unit cell with the Phonopy software.[32]

# RESULTS AND DISCUSSION

## Phase Transitions

Details of the X-ray diffraction data collection, structure refinement, and crystallographic parameters are provided in Tables S1, S2, S3, and S4 of the SI. Examples of reconstructed reciprocal-space precession-images are shown in Figure S2 in the SI. The CIF files for the crystal structures determined at each measured pressure have been deposited with the Cambridge Crystallographic Data Centre (CCDC) under deposition numbers 2576395, 2576401–2576406, 2576408–2576412, 2576414, 2576416–2576418, 2576428, and 2576429. Any alerts identified

during CIF validation were evaluated and addressed in the corresponding checkCIF reports. Our XRD measurements confirm that the sample adopts the $\beta$-$Cu_2V_2O_7$ structure under ambient conditions. The unit-cell parameters and atomic positions are summarized in Table 1. They agree well with previous studies.[6, 7]

Upon the initial compression step, we observed that the $\beta$-phase was retained at 0.2 GPa. However, upon further compression to 0.3 GPa, changes in the single-crystal XRD data indicated the onset of a phase transition. This observation is consistent with the results reported by Turnbull *et al.*,[6] who found that $\beta$-$Cu_2V_2O_7$ remains stable up to 0.17 GPa and undergoes a phase transition below 0.4 GPa. However, the crystal structure determined in the present work at 0.3 GPa differs from that reported previously at 0.4 GPa. Although both structures have very similar volumes per formula unit (132.8(1) $Å^3$ for $\beta$’ at 0.3 GPa and 133.7(1) $Å^3$ for $\gamma$ at 0.4 GPa), our structure is monoclinic with space group *C*2/*m*, whereas the previously reported high-pressure phase is triclinic ($\gamma$-phase) with space group $P\bar{1}$. To distinguish it from the previously reported HP polymorph, we designate the HP monoclinic phase identified in this work as $\beta$’-$Cu_2V_2O_7$.

The unit cell and the atomic positions of $\beta$’-$Cu_2V_2O_7$ at 0.3 GPa are summarized in Table 1. Additional information can be found in the SI and in the CIF files deposited in CCDC. The phase transition causes a volume reduction of 9% indicating that the structural transformation can be characterized as a first-order transition. The structure of $\beta$’-$Cu_2V_2O_7$ is represented in Figure 1(b). In HP $\beta$’-$Cu_2V_2O_7$ the unit-cell contains two crystallographically distinct Cu atoms and three independent V atoms, giving rise to multiple Cu and V coordination environments. The crystal structure is built from corner- and edge-sharing $CuO_5$/$CuO_6$ and $VO_4$/$VO_5$ coordination polyhedra forming a three-dimensional framework. Compared with the $\beta$ and $\gamma$ polymorphs, $\beta$’-$Cu_2V_2O_7$ structure exhibits a similar differentiation of Cu coordination environments to the $\gamma$ phase.[6]

**Table 1:** Crystal structure informational of $\beta$- (0 GPa), $\beta'$- (0.3 GPa), $\gamma'$- (3.3 GPa), and $\gamma''$- (8.4 GPa) $Cu_2V_2O_7$.

| $\beta$- $Cu_2V_2O_7$ (0 GPa), space group $C2/c$, $a$ = 7.6820(2) Å, $b$ = 8.0448(4) Å, $c$ = 10.1127(4) Å, and $\beta$ = 110.304(4)º. | | | | |
| --- | --- | --- | --- | --- |
| Atom | Site | X | y | z |
| Cu | 8f | 0.30976(4) | 0.57366(4) | 0.51406(3) |
| V | 8f | 0.27454(5) | 0.22339(6) | 0.71253(4) |
| O1 | 8f | 0.2340(4) | 0.2529(4) | 0.8706(2) |
| O2 | 4e | 0.5 | 0.1376(5) | 0.75 |
| O3 | 8f | 0.1226(4) | 0.0891(2) | 0.6034(2) |
| O4 | 8f | 0.2619(4) | 0.4037(4) | 0.6318(2) |
| $\beta'$- $Cu_2V_2O_7$ (0.3 GPa), space group $C2/m$, $a$ = 10.1098(2) Å, $b$ = 8.2735(2) Å, $c$ = 9.6393(2) Å, and $\beta$ = 98.719(2)º. | | | | |
| Atom | Site | x | y | z |
| Cu1 | 4h | 0.5 | 0.82481(13) | 0.5 |
| Cu2 | 8j | 0.34483(9) | 0.67765(12) | 0.22267(11) |
| V1 | 4i | 0.30648(14) | 0.5 | 0.51893(14) |
| V2 | 4i | 0.54645(14) | 1 | 0.18132(15) |
| V3 | 4i | 0.12488(14) | 1 | 0.10256(15) |
| O1 | 4i | 0.1323(6) | 0.5 | 0.5085(7) |
| O2 | 8j | 0.3619(5) | 0.6677(5) | 0.4373(5) |
| O3 | 4i | 0.7206(6) | 1 | 0.2157(7) |
| O4 | 8j | 0.4870(5) | 0.8321(6) | 0.2466(6) |
| O5 | 8j | 0.2165(6) | 0.8354(6) | 0.1157(6) |
| O6 | 4i | -0.0646(6) | 1 | 0.0982(7) |
| O7 | 4i | 0.3795(7) | 0.5 | 0.6864(6) |
| O8 | 2b | 0.5 | 1 | 0 |
| $\gamma'$- $Cu_2V_2O_7$ (3.3 GPa), space group $P\overline{1}$, $a$ = 4.9286(4) Å, $b$ = 4.9605(2) Å, $c$ = 10.361(3) Å, $\alpha$ = 101.991(10)º, $\beta$ = 97.963(12)º, and $\gamma$ = 98.377(4)º. | | | | |
| Atom | Site | x | y | z |
| Cu1 | 2i | 0.21780(17) | 0.45164(13) | 0.92273(18) |
| Cu2 | 2i | 0.1269(2) | 0.13630(14) | 0.6360(2) |
| V1 | 2i | 0.7844(2) | 0.52611(17) | 0.5950(2) |
| V2 | 2i | 0.6192(2) | 0.98489(17) | 0.8385(2) |
| O1 | 2i | 0.8707(11) | 1.2375(9) | 0.9485(11) |
| O2 | 2i | 0.5480(11) | 0.7000(8) | 0.9036(11) |
| O3 | 2i | 0.3190(11) | 0.1212(9) | 0.8090(11) |
| O4 | 2i | 0.9752(13) | 0.4787(10) | 0.7303(13) |
| O5 | 2i | 0.9241(10) | 0.2449(8) | 0.4776(11) |
| O6 | 2i | 0.7325(13) | 0.8940(9) | 0.6877(13) |
| O7 | 2i | 0.4595(13) | 0.3568(9) | 0.5851(13) |

| $\gamma$’’- $Cu_2V_2O_7$ (8.4 GPa), space group $P\bar{1}$, $a$ = 4.8308(2) Å, $b$ = 5.0412(2) Å, $c$ = 9.821(2) Å, $\alpha$ = 97.147(9)º, $\beta$ = 99.406(9)º, and $\gamma$ = 100.995(4)º. | | | | |
|---|---|---|---|---|
| Atom | Site | x | y | z |
| Cu1 | 2i | 0.2137(2) | 0.43001(16) | 0.9233(2) |
| Cu2 | 2i | 0.1285(2) | 0.12282(14) | 0.6387(2) |
| V1 | 2i | 0.6385(2) | 0.9525(2) | 0.8355(4) |
| V2 | 2i | 0.7935(2) | 0.5270(2) | 0.5998(4) |
| O1 | 2i | 0.8680(13) | 0.2032(9) | 0.9517(13) |
| O2 | 2i | 0.5711(13) | 0.6539(9) | 0.9051(13) |
| O3 | 2i | 0.3288(13) | 0.0617(9) | 0.8080(13) |
| O4 | 2i | 0.9887(14) | 0.4873(9) | 0.7455(15) |
| O5 | 2i | 0.9078(13) | 0.2553(9) | 0.4850(13) |
| O6 | 2i | 0.7603(11) | 0.8956(9) | 0.6774(12) |
| O7 | 2i | 0.4512(12) | 0.3680(9) | 0.5965(12) |

The bond distances in the three phases can be compared in Table 2. In the ambient-pressure $\beta$ phase, Cu occupies a single crystallographic site with a distorted $CuO_5$ square-pyramidal coordination environment, while V is tetrahedrally coordinated. In contrast, both the $\beta'$ and $\gamma$ phases contain two crystallographically independent Cu sites, resulting in two distinct Cu coordination geometries, $CuO_5$ and $CuO_6$. In $\beta$’-$Cu_2V_2O_7$ one Cu site forms a distorted $CuO_5$ trigonal bipyramidal polyhedron, with Cu–O distances ranging from 1.937(4) to 2.426(7) Å, whereas the second Cu site adopts a distorted $CuO_6$ octahedral coordination with Cu–O distances between 1.914(5) and 2.189(7) Å. This is comparable to the $\gamma$ phase but having the $\beta$’-phase more regular Cu coordination polyhedral units than the $\gamma$-phase (see Table 2). However, in contrast to both $\beta$ and $\gamma$ phases, $\beta$’-$Cu_2V_2O_7$ contains three independent V sites. Two of them retain tetrahedral coordination, like the V environment in the $\beta$ and $\gamma$ structures, but the third V atom in $\beta$’-$Cu_2V_2O_7$ adopts a strongly distorted $VO_5$ trigonal bipyramidal polyhedron, with additional long V–O contacts. Therefore, the $\beta \rightarrow \beta'$ transition involves not only a rearrangement of the Cu coordination network, including the appearance of $CuO_6$ units, as in the $\beta \rightarrow \gamma$ transition, but also a significant increase in the complexity of the V sublattice.

The $\beta$ (*C2/c*) $\rightarrow$ $\beta'$ (*C2/m*) $\rightarrow$ $\gamma'$ ($P\bar{1}$) $\rightarrow$ $\gamma''$ ($P\bar{1}$) transition sequence is clearly resolved from the X-ray diffraction data, while reciprocal-space reconstructions provide independent support for the corresponding space-group assignments.

Figure S2 in the SI presents reconstructed precession images of the (*hk3*) plane at selected pressures. The distinction between ($C2/c$) and ($C2/m$) is given by their different systematic reflection conditions: for (*h0l*) reflections, ($C2/c$) requires ($h, l$ = 2n), whereas ($C2/m$) requires only ($h$ = 2n). Thus, (*h0l*) reflections with odd ($l$) are forbidden in ($C2/c$) but allowed in ($C2/m$). Although the high-pressure experimental geometry limits the number of reflections accessible in the (*h0l*) zone, the (*hk3*) reconstruction provides complementary evidence. In the $\beta'$ phase, the $(\bar{6}03)$, $(\bar{4}03)$, and $(\bar{2}03)$ reflections exhibit significant intensity. Their presence is incompatible with the ($C2/c$) extinction conditions and consistent with ($C2/m$), providing evidence for the ($C2/c$) → ($C2/m$) symmetry change. In contrast, the $P\bar{1}$ phases have no systematic reflection conditions, consistent with the absence of translational symmetry elements beyond identity and inversion.

**Table 2:** Bond distances for the different structure of $Cu_2V_2O_7$. We include results obtained from XRD and DFT. For the $\gamma$-phase we report results from the literature.[10]

| $\beta$-$Cu_2V_2O_7$ | | $\beta'$-$Cu_2V_2O_7$ | | $\gamma$-$Cu_2V_2O_7$[10] |
| --- | --- | --- | --- | --- |
| $C2/c$ – 0 GPa | | $C2/m$ - 0.3 GPa | | $P\bar{1}$ - 0.4 GPa |
| XRD | DFT | XRD | DFT | XRD |
| Cu-O<br>1.930(3) Å<br>1.950(3) Å<br>1.955(3) Å<br>1.956(3) Å<br>2.258(3) Å | Cu-O<br>1.909 Å<br>1.934 Å<br>1.936 Å<br>1.938 Å<br>2.297 Å | Cu1-O<br>1.937(4) Å x 2<br>1.967(4) Å x 2<br>2.426(7) Å x 2<br>Cu2-O<br>1.914(5) Å<br>1.926(4) Å<br>2.016(6) Å<br>2.066(7) Å<br>2.189(7) Å | Cu1-O<br>1.924 Å x2<br>1.956 Å x 2<br>2.415 Å x 2<br>Cu2-O<br>1.903 Å<br>1.915 Å<br>2.001 Å<br>2.056 Å<br>2.180 Å | Cu1-O<br>1.909(3) Å<br>1.950(3) Å<br>1.959(3) Å<br>2.008(3) Å<br>2.421(3) Å<br>2.540(3) Å<br>Cu2-O<br>1.909(3) Å<br>1.923(3) Å<br>1.931(3) Å<br>1.989(3) Å<br>2.348(3) Å |
| V-O<br>1.651(4) Å<br>1.689(2) Å<br>1.748(3) Å<br>1.779(2) Å | V-O<br>1.630 Å<br>1.694 Å<br>1.737 Å<br>1.798 Å | V1-O<br>1.668(8) Å<br>1.728(5) Å x 2<br>1.745(6) Å<br>V2-O<br>1.668(5) Å x 2<br>1.745(2) Å<br>1.751(6) Å<br>V3-O<br>1.637(5) Å x 2<br>1.902(6) Å<br>1.937(10) Å<br>2.054(9) Å | V1-O<br>1.657 Å<br>1.719 Å x2<br>1.737 Å<br>V2-O<br>1.659 Å x2<br>1.736 Å<br>1.741 Å<br>V3-O<br>1.627 Å x2<br>1.894 Å<br>1.926 Å<br>2.046 Å | V1-O<br>1.665(3) Å<br>1.689(3) Å<br>1.704(3) Å<br>1.837(3) Å<br>V2-O<br>1.648(3) Å<br>1.727(3) Å<br>1.740(3) Å<br>1.779(3) Å |

| $\gamma'$-$Cu_2V_2O_7$ | | $\gamma''$-$Cu_2V_2O_7$ | | |
|---|---|---|---|---|
| $P\bar{1}$ – 3.3 GPa | | $P\bar{1}$ – 8.4 GPa | | |
| XRD | DFT | XRD | DFT | |
| Cu1-O | Cu1-O | Cu1-O | Cu1-O | |
| 1.952(7) Å | 1.940 Å | 1.918(8) Å | 1.893 Å | |
| 1.960(7) Å | 1.941 Å | 1.922(7) Å | 1.895 Å | |
| 1.962(8) Å | 1.949 Å | 1.968(11) Å | 1.954 Å | |
| 1.981(7) Å | 1.958 Å | 1.985(13) Å | 1.956 Å | |
| 2.218(12) Å | 2.214 Å | 2.226(8) Å | 2.226 Å | |
| 2.319(10) Å | 2.314 Å | 2.262(8) Å | 2.240 Å | |
| Cu2-O | Cu2-O | Cu2-O | Cu2-O | |
| 1.929(11) Å | 1.925 Å | 1.874(12) Å | 1.865 Å | |
| 1.970(6) Å | 1.944 Å | 1.932(8) Å | 1.898 Å | |
| 2.013(10) Å | 2.010 Å | 1.964(10) Å | 1.958 Å | |
| 2.029(9) Å | 2.019 Å | 2.043(7) Å | 2.003 Å | |
| 2.069(8) Å | 2.046 Å | 2.090(7) Å | 2.099 Å | |
| 2.321(9) Å | 2.309 Å | 2.271(8) Å | 2.279 Å | |
| V1-O | V1-O | V1-O | V1-O | |
| 1.656(12) Å | 1.652 Å | 1.637(13) Å | 1.637 Å | |
| 1.675(7) Å | 1.665 Å | 1.688(6) Å | 1.690 Å | |
| 1.925(8) Å | 1.905 Å | 1.887(9) Å | 1.879 Å | |
| 1.948(7) Å | 1.924 Å | 1.965(6) Å | 1.966 Å | |
| 2.025(8) Å | 2.015 Å | 1.999(9) Å | 1.997 Å | |
| 2.301(12) Å | 2.297 Å | 2.268(11) Å | 2.241 Å | |
| V2-O | V2-O | V2-O | V2-O | |
| 1.701(8) Å | 1.691 Å | 1.680(8) Å | 1.661 Å | |
| 1.723(6) Å | 1.707 Å | 1.683(7) Å | 1.680 Å | |
| 1.726(13) Å | 1.717 Å | 1.727(8) Å | 1.726 Å | |
| 1.730(6) Å | 1.720 Å | 1.758(12) Å | 1.776 Å | |

The different phase transition observed at very low pressure in the present experiments performed under He, compared with previous measurements using a ME PTM[6] may initially appear unusual. In other HP experiments, differences in phase-transition behavior have been attributed to deviatoric stresses.[33, 34] In the case of $\beta$-$Cu_2V_2O_7$, however, non-hydrostatic conditions can be excluded as the origin of the observed differences. He remains fully hydrostatic over the pressure range investigated in the present study, whereas ME is quasi-hydrostatic.[16] Moreover, at the pressure of the $\beta$-$\gamma$ transition reported in the previous study (0.4 GPa, ME is a fluid and has no measurable shear modulus below 10 GPa.[35] Therefore, neither PTM is expected to generate significant deviatoric stresses under the conditions of the present experiments.

Another possible explanation for the discrepancy is that He penetrates the $\beta$-$Cu_2V_2O_7$ structure. Pressure-induced incorporation of He has been reported in framework materials such as arsenolite[36] and hybrid perovskites,[37] as well as in dense, compact structures such as $SiO_2$.[38, 39] Given that $\beta$-$Cu_2V_2O_7$ is a layered compound, He incorporation might therefore be conceivable and could potentially stabilize a structure different from that obtained using the non-penetrating ME PTM. However, this possibility can be excluded based on two observations. Difference-Fourier analysis revealed no significant residual electron density that could indicate the incorporation or intercalation of He into lattice voids. Additionally, the volume per formula unit (V/Z) of the $\beta'$ phase obtained under He does not show any increase relative to that of the $\gamma$ phase obtained under ME. Indeed, V/Z for the $\beta'$ phase at 0.3 GPa is 0.6% smaller than that of the $\gamma$ phase at 0.4 GPa. This provides no evidence for He incorporation into the $Cu_2V_2O_7$ structure, which would be expected to produce some degree of lattice expansion.[40]

Kinetic effects can also influence pressure-induced phase transitions, particularly first-order transitions, and may lead to differences between the observed and equilibrium transition pressures.[41] However, such effects are unlikely to account for the differences between the experiments performed with He and ME. Both measurements were conducted at the same temperature, and the pressure was increased sufficiently slowly to allow the sample to equilibrate at each pressure point. Consequently, differences in the pressure-loading rate or insufficient equilibration are unlikely to be responsible for the distinct transition behavior observed with the two PTMs.

A further possible explanation for the discrepancy between the present and previous experiments is related to differences in the X-ray sources and experimental setups, which result in substantially different X-ray energy densities at the sample. The present study was performed at the ESRF using a beam size of $1.5 \times 1.5\ \mu m^2$, whereas the previous experiments[6] were conducted at the ALBA synchrotron using a beam size of $20 \times 20\ \mu m^2$ and with a laboratory X-ray source with a beam size of $60 \times 60\ \mu m^2$. The ESRF source has a brilliance approximately three orders of magnitude higher than that of ALBA and approximately ten orders of magnitude higher than that of a laboratory X-ray source. Consequently, the localized power density delivered to the sample within the DAC is substantially higher in the ESRF setup than in the other experimental configurations.

Such extreme localized energy density may produce non-negligible effects within the probed sample volume. Localized micro-heating or electronic excitations could reduce the activation barriers for structural transformations and thereby influence the observed sequence of high-pressure phases. Recent experimental studies provide examples consistent with this possibility.[42] Among the possible explanations considered for the discrepancy between the present and previous studies,[6] we therefore consider differences in the X-ray energy absorbed by the sample to be a plausible explanation. Further experiments specifically designed to assess the influence of X-ray dose and beam size will be required to test this hypothesis; such investigations are beyond the scope of the present study.

After the transition to the $\beta$’-phase, we detected this phase remains stable from 0.3 GPa to 2.7 GPa. Upon further compression, at 3.3 GPa, the single-crystal XRD data exhibited pronounced changes, including a reduction in crystal symmetry accompanied by a significant decrease in the unit-cell volume. These observations provide clear evidence for a second pressure-induced phase transition to a triclinic structure with space group $P\bar{1}$. However, this structure differs from the previously reported $\gamma$ phase.[6] We therefore designate this previously unreported polymorph as $\gamma'$-$Cu_2V_2O_7$.

The refined unit-cell parameters and atomic coordinates of $\gamma'$-$Cu_2V_2O_7$ at 3.3 GPa are listed in Table 1, and its crystal structure is shown in Figure 1. The structure contains two crystallographically independent $CuO_6$ octahedra together with $VO_6$ octahedra and $VO_4$ tetrahedra. It is built from alternating copper-oxide and vanadium-oxide layers. The copper-oxide layers consist of edge-sharing $CuO_6$ octahedra that form extended two-dimensional sheets. These alternate with vanadium-oxide layers composed of edge-sharing $VO_6$ octahedra interconnected through corner-sharing $VO_4$ tetrahedra. The tetrahedra bridge adjacent octahedra, giving rise to a mixed octahedral–tetrahedral vanadium framework within each layer. The stacking of the $CuO_6$ and mixed vanadium-oxide layers along the third crystallographic direction generates the three-dimensional crystal structure. Bond distances are summarized in Table 2.

HP $\gamma'$-$Cu_2V_2O_7$ remains stable up to 7.4 GPa. Upon further compression at 8.4 GPa, we found evidence of a third phase transition. This is from $\gamma'$-$Cu_2V_2O_7$ to another triclinic structure also described by space group $P\bar{1}$, which we designate as $\gamma''$-$Cu_2V_2O_7$. Like $\gamma'$-$Cu_2V_2O_7$ the $\gamma''$-phase contains $CuO_6$ octahedra, $VO_6$ octahedra, and $VO_4$ tetrahedra. The transition is characterized by discontinuities in the unit-cell parameters and volume, as discussed in the last subsection, together with distortions and tilting of the coordination polyhedra. The observed discontinuities are larger than the experimental uncertainties, which are below 0.02%. The crystal structure of $\gamma''$-$Cu_2V_2O_7$ is shown in Figure 1, while the refined structural parameters and atomic coordinates are provided in Table 1 and selected bond distances are listed in Table 2. The $\gamma''$ phase remains stable up to 12.6 GPa. Upon decompression, the quality of the diffraction data did not allow a reliable structural refinement; however, at 0.4 GPa, the diffraction pattern could be indexed to the $\beta'$ phase, indicating a reversible transformation back to the initial high-pressure polymorph. Due to the friction between the piston and cylinder of the DAC, we could not decrease the pressure below 0.4 GPa, which prevents us studying the reversibility of the $\beta$-$\beta'$ transition. At 0.4 GPa, the indexed unit-cell parameters are $a$ = 10.1078(6) Å, $b$ = 8.2826(14) Å, $c$ = 9.6377(10) Å, $\beta$ = 98.754(6)°, and V = 797.46(16) $Å^3$.

The pressure-induced structural sequence of $Cu_2V_2O_7$ can be compared with that reported for $Zn_2V_2O_7$, which is isostructural with $\beta$-$Cu_2V_2O_7$ at ambient pressure [4]. Despite this structural similarity, the two compounds exhibit different sequences of pressure-induced phase transitions. This difference may be related, at least in part, to the distinct electronic configurations of $Cu^{2+}$ $d^9$ and $Zn^{2+}$ $d^{10}$. In particular, the d configuration of $Cu^{2+}$ is associated with Jahn–Teller activity, which may influence the distortion of the $CuO_6$ octahedra in the triclinic phases and, consequently, the structural response of $Cu_2V_2O_7$ under compression. This comparison suggests that, in addition to changes in coordination and polyhedral packing, the electronic configuration of the cation may play a role in determining the high-pressure structural behavior of these compounds. A detailed analysis of polyhedral volumes and a broader comparison with other pyrovanadates would be valuable for further elucidating these effects but are beyond the scope of the present study.

## DFT calculations

Our previous computational study supoported that, under compression, the $\gamma$ phase has a lower enthalpy than the $\beta$ phase, consistent with the experimentally observed $\beta$-$\gamma$ transition.[6] However, that study considered only the $\beta$ and $\gamma$ structures. Here, we extend the computational analysis to include the $\beta'$, $\gamma'$, and $\gamma''$ structures.

The current calculations show that the $\beta'$ and $\gamma$ phases have very similar enthalpies, differing by only a few meV per formula unit over the pressure range relevant to the experimentally observed transition at 0.3–0.4 GPa (see Figure 4). Notably, the enthalpies of both phases become lower than that of the $\beta$ phase at a similar critical pressure of approximately 0.2 GPa, close to the experimental transition pressure. However, the enthalpy of the $\beta'$ phase decreases more rapidly with increasing pressure than that of the $\gamma$ phase. Consequently, above ~0.2 GPa, the $\beta'$ phase becomes energetically more favorable than the $\gamma$ phase.

Furthermore, elastic-constant calculations (see Table S5 in SI) for the $\beta'$ structure satisfy the generalized Born mechanical stability criteria[43] at the pressure conditions relevant to the experimentally observed phase, confirming its mechanical stability. On the ither hand, phonon dispersion calculations (see Fig. S3 in SI) show that all phonon branches are positive supporting dynamic stability. Taken together, the enthalpy and the mechanical and dynamic stability results provide strong theoretical support for the assignment of the experimentally observed high-pressure phase to the $\beta'$ structure.

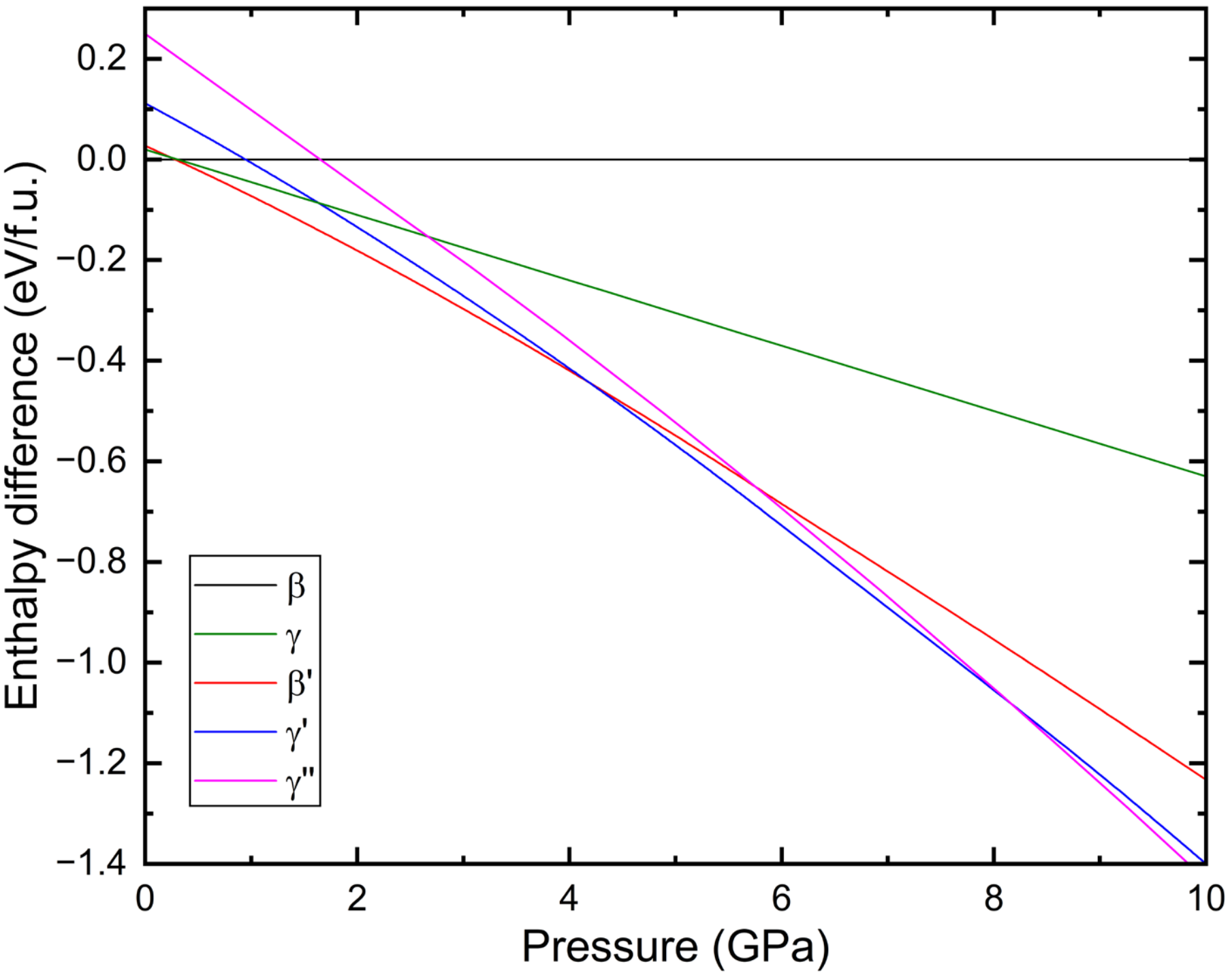

**Figure 4:** Relative enthalpies of the β, β', γ, γ', and γ" polymorphs of $Cu_2V_2O_7$ as a function of pressure obtained from DFT calculations. The small enthalpy differences between the competing structures indicate a shallow energy landscape, providing a thermodynamic basis for the stress-dependent polymorphic behavior observed experimentally.

The very small energetic separation between the β' and γ structures suggest that subtle experimental perturbations, such as differences in the amount of X-ray energy absorbed by the sample, could influence their relative stabilization and consequently affect the observed phase-transition pathway. This possibility is particularly relevant considering the negative thermal expansion reported for $Cu_2V_2O_7$,[44] which indicates an anomalous coupling between temperature and the crystal structure. Thus, local temperature variations produced by differences in the absorbed X-ray energy may induce structural changes that are not simply described by conventional thermal expansion. Under pressure, where the β' and γ phases are nearly degenerate in enthalpy, even relatively small temperature-induced structural changes could modify their relative free energies and/or the kinetic barriers associated with their nucleation and growth.

The near degeneracy of the β' and γ structures, therefore, provides a plausible link between the anomalous thermal expansion of $Cu_2V_2O_7$ and the different phase sequences observed experimentally. In particular, localized X-ray heating could perturb the delicate balance between these competing structures, potentially favoring one transformation pathway over another. The DFT results are thus compatible with the different structural sequences reported experimentally and indicate that the $\beta'$ and $\gamma$ structures correspond to closely competing local minima on a relatively flat free-energy landscape. Consequently, $\beta$-$Cu_2V_2O_7$ may be regarded as exhibiting a thermally sensitive polymorphic landscape in which relatively small local temperature variations can influence the stabilization and transformation of distinct high-pressure structural states. Further temperature-dependent experiments and calculations of the free energies of the competing phases would be required to establish the extent to which local X-ray heating contributes to the observed differences between the experimental phase-transition pathways.

Our DFT calculations further indicate that $\gamma'$-$Cu_2V_2O_7$ becomes energetically more favorable than $\beta'$-$Cu_2V_2O_7$ above 4.2 GPa, supporting the pressure-induced phase transition observed at 3.3 GPa in the present single-crystal XRD experiments. Furthermore, the calculated elastic constants of $\beta'$-$Cu_2V_2O_7$ at 5.4 GPa (see Table S5 in SI), a pressure where $\gamma'$-$Cu_2V_2O_7$ is observed experimentally, satisfy the generalized Born stability criteria.[43] This indicates that the transition is not driven by a mechanical instability. We also calculated the phonon dispersion of $\beta'$-$Cu_2V_2O_7$ at 5.4 GPa, which is shown in Figure S3 in the SI. All phonon branches exhibit positive frequencies, indicating the absence of imaginary phonon modes and confirming the dynamical stability of $\beta'$-$Cu_2V_2O_7$. Therefore, the observed transition is not driven by mechanical or dynamical instabilities, but rather by the pressure-induced enthalpic stabilization of the $\gamma'$ phase.

The occurrence of the triclinic-to-triclinic transition is also supported by our DFT calculations, which predict the stabilization of the $\gamma''$ phase at 8 GPa, which is very close to the transition pressure determined from present experiments, 8.4 GPa. The difference between the calculated and experimental transition pressures is within the range that can reasonably arise from differences between 0 K DFT calculations and finite-temperature DAC experiments.[45] As shown in the next section, DFT accurately describes the pressure-induced changes in the lattice parameters. In addition, the bond distances are also well reproduced by DFT, as evidenced by the very good agreement between the interatomic distances obtained from XRD measurements and those calculated by DFT, as reported in Table 2. Overall, these results demonstrate that the DFT approximation employed in this study provides a reliable and accurate description of the structural properties of the material under investigation.

## Compressibility

From the experiments, we determined the pressure dependence of the unit-cell parameters of the four phases identified in this study. The results are summarized in Figures 5 and 6, together with the corresponding results from DFT calculations. Figure 5 shows that the compression in the $\beta'$-phase is anisotropic. The $b$-axis is the most compressible, whereas the $a$-axis is the least compressible. In addition, the $\beta$ angle remains nearly constant from 0.3 to 2.7 GPa (see Figure 6).

The $\gamma'$ phase also exhibits anisotropic compression. As shown in Figure 5, the $a$ and $b$ lattice parameters are nearly equal and display a similar pressure dependence. These two axes are less compressible than the $c$ axis, which is the most compressible axis. In contrast, all three angles, $\alpha$, $\beta$, and $\gamma$, exhibit pronounced pressure-induced changes (see Figure 6). Figure 5 also shows that the triclinic $\gamma''$ structure exhibits similar linear compressibility along all three crystallographic axes, thereby preserving the $a$:$b$:$c$ ratio. However, the structure accommodates the applied strain through pressure-induced shear distortion, as evidenced by the pressure dependence of the $\alpha$, $\beta$, and $\gamma$ angles shown in Figure 6.

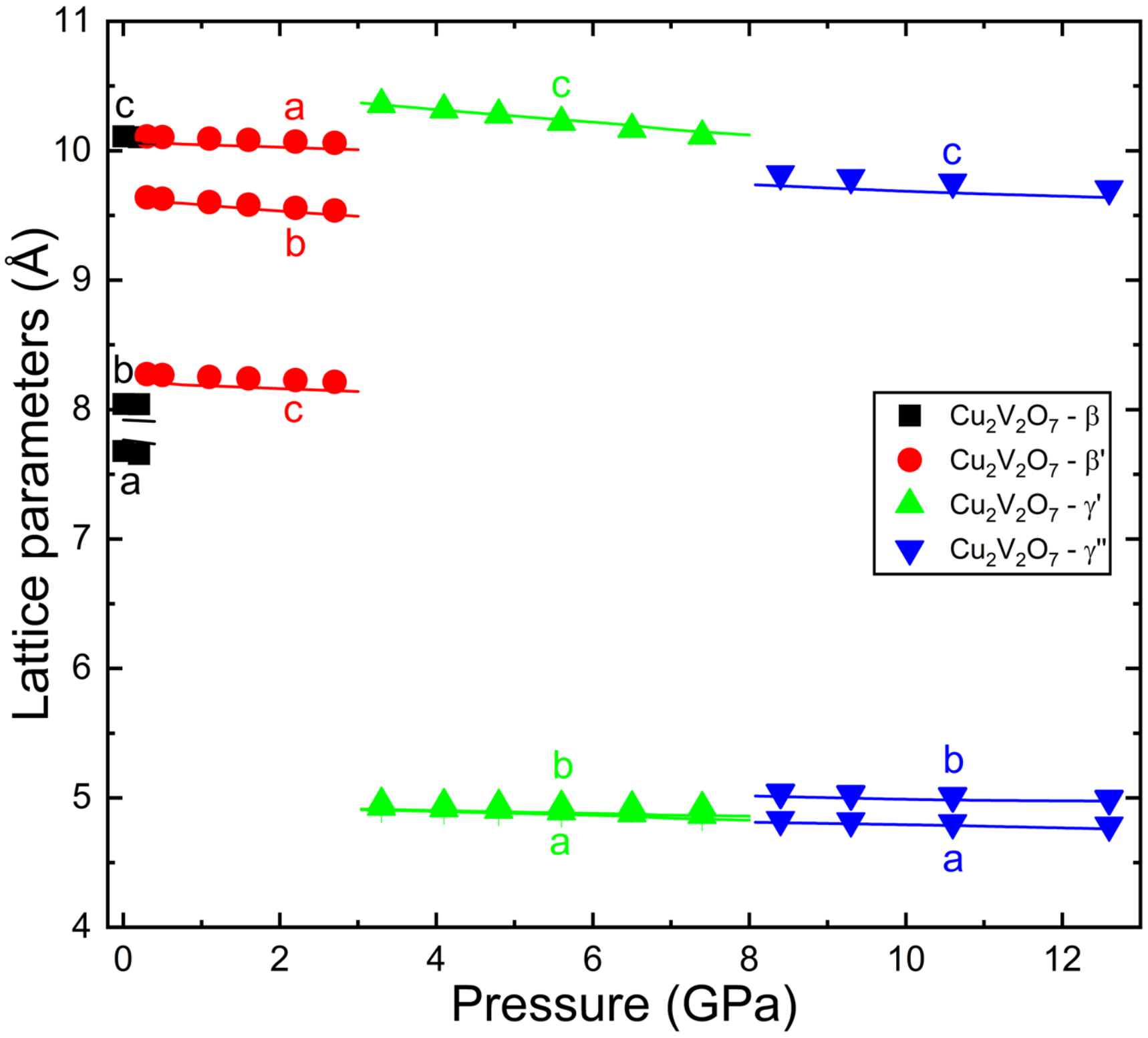

**Figure 5:** Pressure dependence of lattice parameters of the different polymorphs of $Cu_2V_2O_7$ determined from XRD. Symbols are from experiments and lines from DFT calculations. Symbols are larger than error bars.

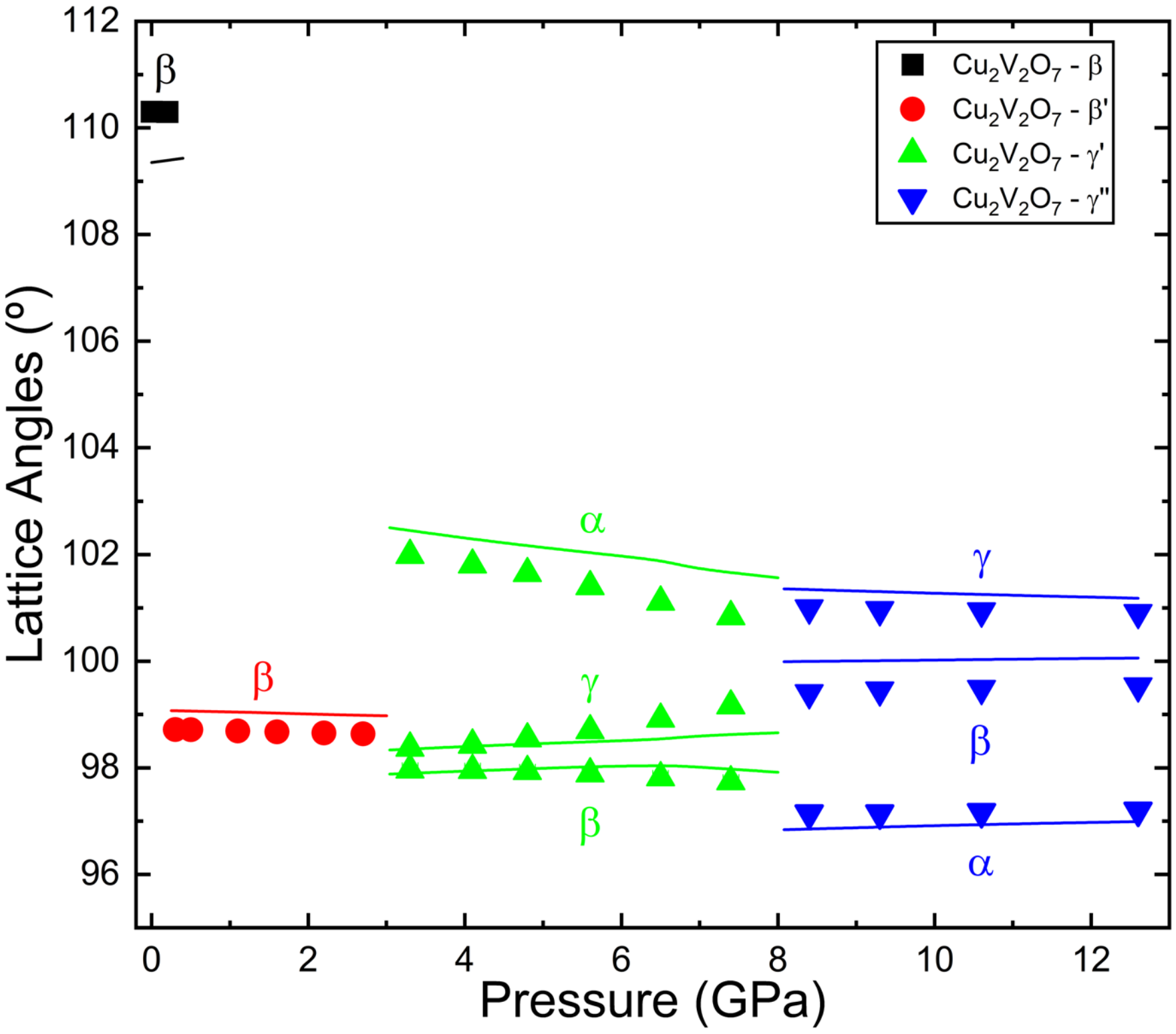

**Figure 6:** Pressure dependence of lattice angles of the different polymorphs of $Cu_2V_2O_7$ determined from XRD. Symbols are from experiments and lines from DFT calculations. Symbols are larger than error bars.

In Figures 5 and 6, it can also be observed the discontinuity of unit-cell parameters and angles from 7.4 to 8.4 GPa evidencing the $\gamma'$-$\gamma''$ transition. Figure 6 also shows that lattice angles follow a different pressure dependence in the two triclinic structures.

The pressure evolution of the lattice parameters obtained from DFT closely reproduces the experimental results for all four polymorphs. Not only are the calculated compression trends correctly described, but the calculations also capture the discontinuities associated with each structural transition. The agreement extends to the anisotropy of the compression, with both experiment and theory identifying the *b* axis as the most compressible direction in $\beta'$-$Cu_2V_2O_7$ and the *c* axis as the softest direction in the $\gamma'$ polymorph. The calculated lattice angles likewise reproduce the experimentally observed evolution for all phases. The small differences between calculated and measured lattice parameters, typically below a few percent throughout the investigated pressure range, are consistent with the expected limitations of zero-temperature DFT calculations compared with room-temperature experiments.[45] Overall, the excellent agreement provides strong validation of the computational approach and confirms that the AM05+U methodology accurately describes both the elastic response and the structural evolution of $Cu_2V_2O_7$ under compression.

Figure 7 shows the pressure dependence of the unit-cell volume. There are several facts to highlight from it. The low-pressure phase is more compressible than the three HP phases. There is a 9% discontinuity in the unit-cell volume at the $\beta$-$\beta'$ transition and a 6.5 discontinuity at the $\beta'$-$\gamma'$ transition. There is a total volume reduction of 25% from ambient pressure to 12.6 GPa. Approximately 16% of the volume reduction arises from the structural transformations between the $\beta$ and $\gamma''$ polymorphs, while the remaining compression occurs within the individual phases. The substantial volume collapse from 0 to 12.6 GPa is consistent with the progressive increase in Cu and V coordination numbers, leading to denser polyhedral packing and enhanced framework rigidity. Figure 8 focuses on the $\gamma'$ and $\gamma''$ phases, highlighting the approximately 1% volume discontinuity at this transition.

Regarding the agreement between theory and experiment, the calculated unit-cell volume of $\beta$-$Cu_2V_2O_7$ agrees very well with the experimental value, whereas the calculated volumes of the three HP polymorphs are systematically smaller than the experimental values. The deviations are approximately 1.6%, 1.4%, and 2.1% for the $\beta'$, $\gamma'$, and $\gamma''$ phases, respectively. This systematic underestimation may partly reflect the difference between static-lattice DFT calculations at 0 K and experiments performed at finite temperature, although its precise origin remains undetermined. Nevertheless, the calculations reproduce the overall pressure-induced volume reduction and the discontinuities associated with the structural transitions.

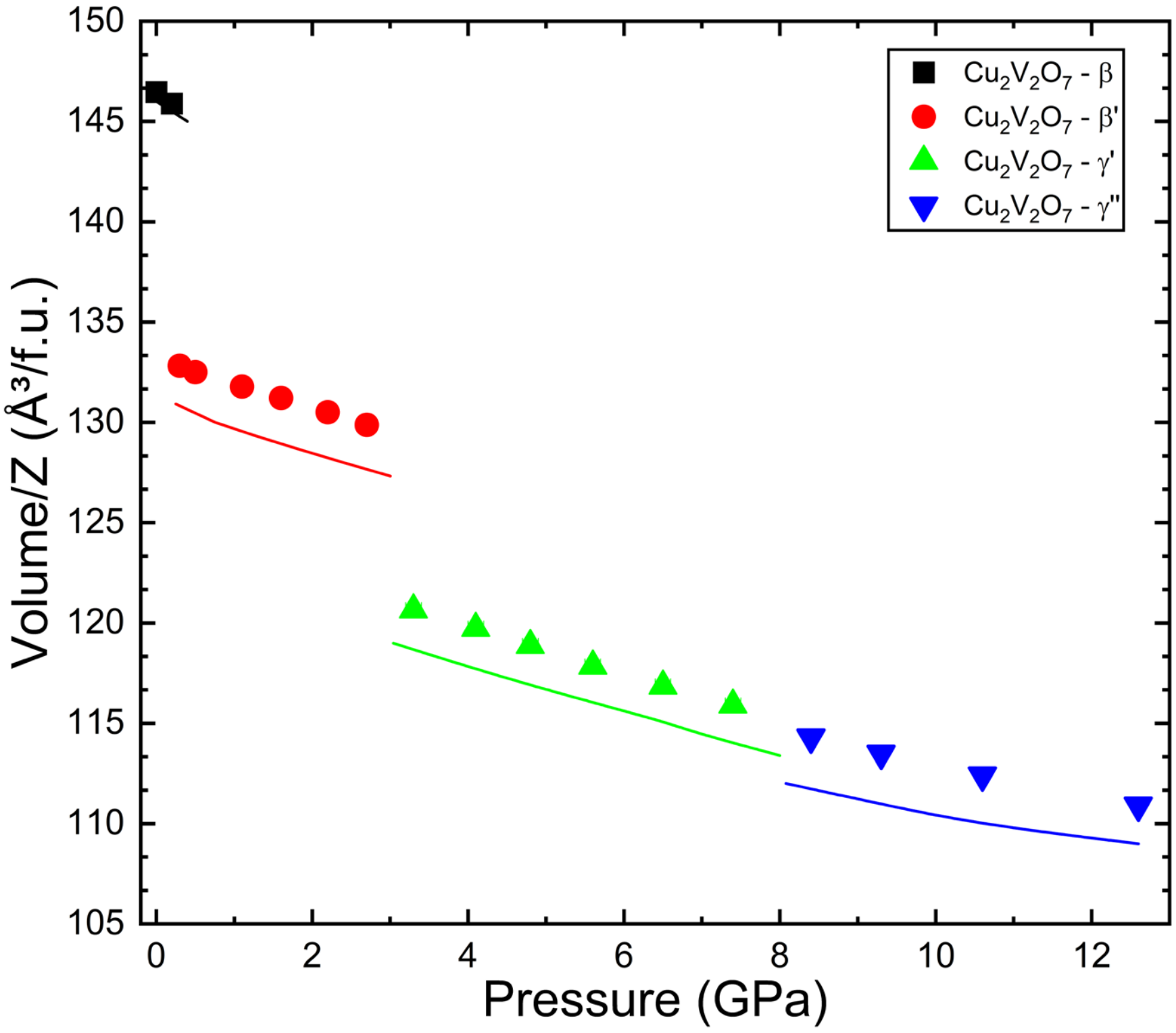

**Figure 7:** Pressure dependence of the unit-cell volume of the different polymorphs of $Cu_2V_2O_7$ determined from XRD. Symbols are from experiments and lines from DFT calculations. Symbols are larger than error bars.

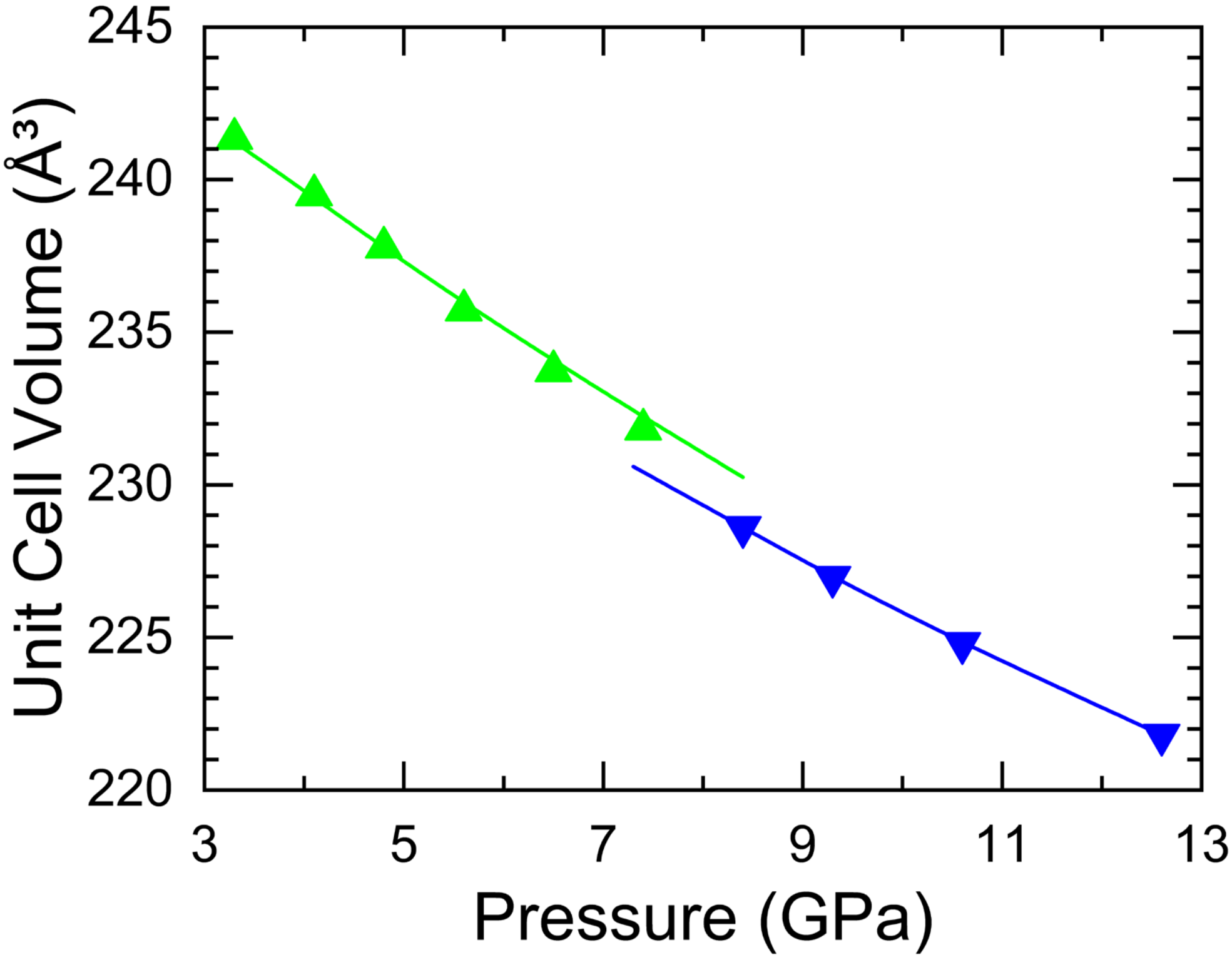

**Figure 8:** Pressure dependence of the unit-cell volume of $\gamma$’- and $\gamma$’’-$Cu_2V_2O_7$. Symbols are from XRD, and lines are the EoS obtained from fits to experimental results which are described in the text. Symbols are larger than error bars.

Before discussing in detail, the pressure dependence of the HP phases we will focus on $\beta$-$Cu_2V_2O_7$. The results are shown in Figure 9, compared with the previous experiment[6] and DFT calculations. The present and the DFT results exhibit similar compressibility, whereas the previously reported data show a larger compressibility. In both experiments, only a few pressure–volume data points were available; therefore, the bulk modulus was here estimated for both set of data using the finite-difference form of $B_0 = -V_0(\partial P/\partial V)$,[46] rather than by fitting a Birch–Murnaghan equation of state.[29] For comparison, the pressure–volume dependence obtained from calculations for $\beta$-$Cu_2V_2O_7$ was analyzed using the second-order Birch–Murnaghan equation of state.

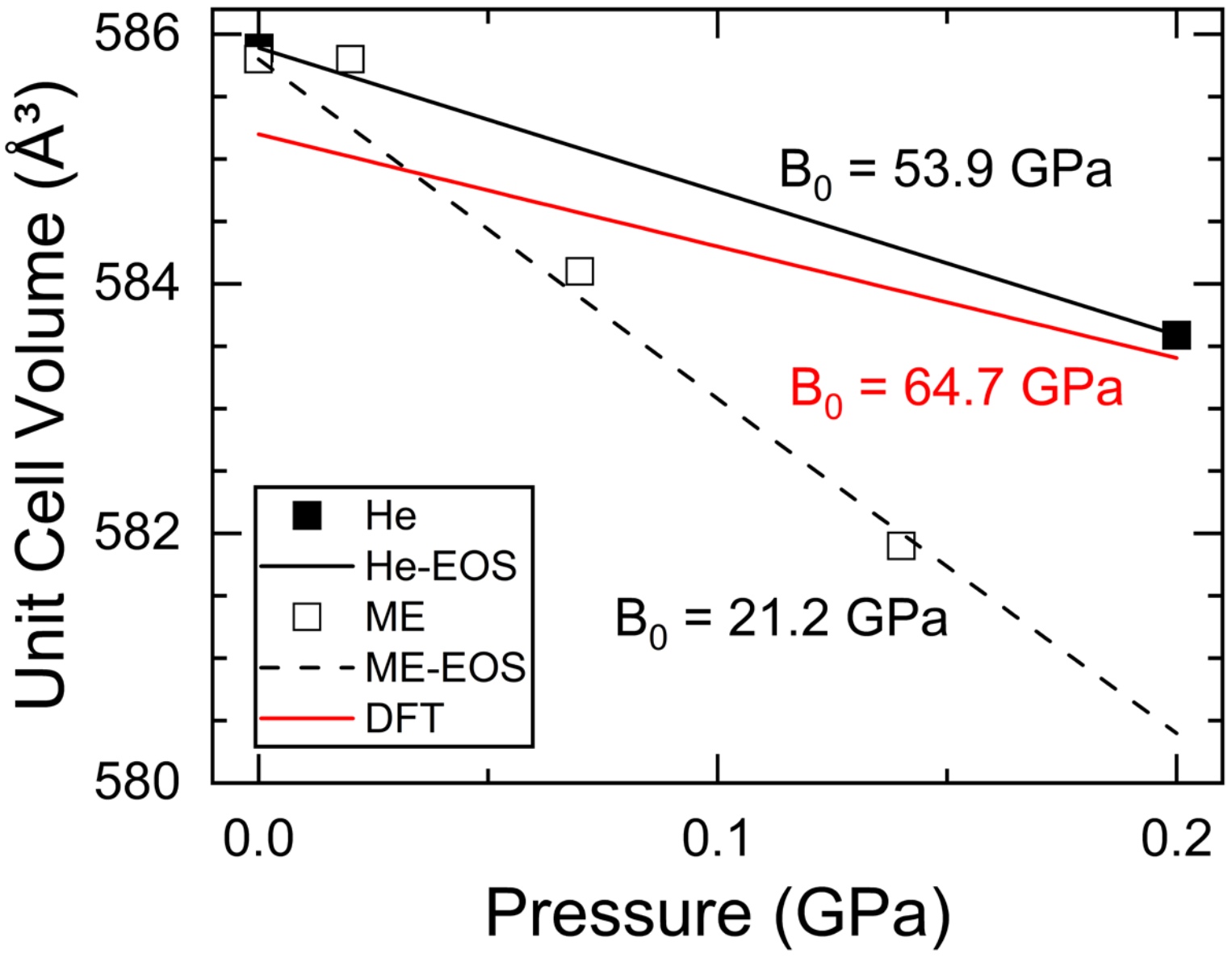

**Figure 9:** Pressure dependence of the unit-cell volume of $\beta$-$Cu_2V_2O_7$. We include results from the present study (■) and previous study (□). The solid black line is the EoS from the current experiment (He as PTM), the dashed black line is the EoS from the previous experiment (ME as PTM), and the red line is the result of DFT calculations. Symbols are larger than error bars.

The bulk modulus determined from our experiments is 53.9 GPa is in close agreement with ab initio predictions ($B_0$ = 64.7 GPa), while a lower value is obtained from a fit we performed here to the results from the previous study[6] ($B_0$ = 21.2 GPa). The small discrepancy between current experiments and calculations within the range commonly observed between experimental and theoretical EoS parameters and may arise from the finite-temperature nature of the experiment and the idealized conditions assumed in the calculations.[45] The current bulk modulus also aligns well with the bulk modulus of $\alpha$-$Cu_3V_2O_8$ ($B_0$ = 58(9) GPa),[5] which is consistent with the fact that $\alpha$-$Cu_3V_2O_8$ and $\beta$-$Cu_2V_2O_7$ have similar structural frameworks. All results suggest that compressibility of $\beta$-$Cu_2V_2O_7$ might be overestimated in the previous study.[6] Further measurements with a larger number of pressure–volume points and using ME as PTM would be useful to clarify the origin of the low bulk modulus obtained from the previous study.[6]

The pressure–volume data for the HP polymorphs of $Cu_2V_2O_7$ were fitted using a third-order Birch–Murnaghan EoS[27]. The value of the zero-pressure unit-cell volume ($V_0$), the bulk modulus at zero pressure ($B_0$), and its pressure derivative ($B_0'$) are given in Table 3 and compared with the parameters of the low-pressure phase.

The value of $V_0$ decreases systematically along the compression sequence $\beta \rightarrow \beta' \rightarrow \gamma' \rightarrow \gamma''$, from 146.5 to 122.7 $Å^3$, corresponding to an overall $V_0$ reduction of approximately 16%. This trend reflects the progressive densification of the crystal structure as pressure induces successive structural phase transitions.

**Table 3:** Volume at zero pressure ($V_0$) per formula unit (Z), bulk modulus at zero pressure ($B_0$), and its pressure derivative ($B_0'$). We include results from experiments and calculations. For the three HP phases, we have used a third-order Birch-Murnaghan EoS. For the low-pressure phase, we used the second-order EoS. *$V_0$ was fixed to the ambient-pressure value. $^{\dagger}B_0$ was determined from a linear fit. $^{\ddagger}B_0'$ was fixed to 4 (second-order EoS).

| | Method | $V_0$/Z ($Å^3$) | $B_0$ (GPa) | $B_0'$ |
|---|---|---|---|---|
| $\beta$-$Cu_2V_2O_7$ | XRD | 146.5* | 53.9(3.0)$^{\dagger}$ | |
| | DFT | 146.3 | 64.7 | 4$^{\ddagger}$ |
| $\beta'$-$Cu_2V_2O_7$ | XRD | 133.2(2) | 88(6) | 3.7(3) |
| | DFT | 131.1 | 87.1 | 3.7 |
| $\gamma'$-$Cu_2V_2O_7$ | XRD | 124.7(2) | 94(6) | 3.0(3) |
| | DFT | 123 | 94.8 | 3.1 |
| $\gamma''$-$Cu_2V_2O_7$ | XRD | 122.7(2) | 103(6) | 3.6(5) |
| | DFT | 120.1 | 104.1 | 3.7 |

Table 3 demonstrates an excellent overall agreement between the EoS parameters obtained from single-crystal XRD and DFT calculations. For all four polymorphs, the calculated equilibrium volumes differ from the experimental values by less than approximately 2%, while the calculated bulk moduli reproduce the experimental values within the corresponding experimental uncertainties. Likewise, the pressure derivatives of the bulk modulus are nearly identical for the three high-pressure phases, confirming that the theoretical calculations correctly describe not only the equilibrium structures but also their response to compression.

The structural evolution of $Cu_2V_2O_7$ is accompanied by a marked increase in the bulk modulus. The ambient-pressure $\beta$-phase exhibits the highest compressibility, with $B_0$ = 53.9(3.0) GPa, whereas the HP polymorphs are significantly stiffer, with bulk moduli of 88(6), 94(6), and 103(6) GPa for $\beta'$, $\gamma'$, and $\gamma''$, respectively. The increase in ($B_0$) correlates with the pressure-induced changes in the coordination environments of both Cu and V. The $\beta$ phase consists exclusively of $CuO_5$ square pyramids and $VO_4$ tetrahedra. Upon transformation to the $\beta'$ phase, part of the Cu atoms increases their coordination to $CuO_6$ octahedra, while a fraction of the vanadium atoms adopts $VO_5$ coordination, producing a mixed framework of $CuO_5$, $CuO_6$, $VO_4$, and $VO_5$ polyhedra. At higher pressures, the $\gamma'$ and $\gamma''$ polymorphs are characterized by $CuO_6$ octahedra together with both $VO_6$ octahedra and $VO_4$ tetrahedra. This progressive increase in cation coordination and the formation of more densely connected polyhedral networks reduce the structural degrees of freedom available for compression, resulting in significantly lower compressibility. The substantially larger bulk moduli determined in the present work indicate that the pressure-stabilized $\gamma'$ and $\gamma''$ structures possess a considerably greater resistance to compression, consistent with their smaller unit-cell volumes and the presence of higher coordination environments around both Cu and V.

Overall, the EoS results demonstrate a clear relationship between pressure-induced structural evolution and mechanical properties in $Cu_2V_2O_7$. The progressive conversion of $CuO_5$ polyhedra into $CuO_6$ octahedra, together with the appearance of higher-coordinated vanadium polyhedra ($VO_5$ and $VO_6$), leads to denser crystal frameworks with enhanced resistance to compression. This systematic increase in incompressibility is reflected in the evolution of the bulk modulus from approximately 54 GPa for the $\beta$ phase to more than 100 GPa for the $\gamma''$ polymorph.

## CONCLUSION

In this work, we have investigated the structural evolution of $\beta$-$Cu_2V_2O_7$ under compression by in-situ single-crystal X-ray diffraction in a diamond-anvil cell using helium as the pressure-transmitting medium. The measurements reveal a complex sequence of pressure-induced polymorphic transformations, consisting of $\beta \rightarrow \beta' \rightarrow \gamma' \rightarrow \gamma''$, with the $\beta'$, $\gamma'$, and $\gamma''$ phases appearing at approximately 0.3, 3.3, and 8.4 GPa, respectively. The high-pressure phases remain stable over extended pressure intervals, with $\gamma''$ persisting up to the highest pressure investigated, 12.6 GPa.

The structural transformations are accompanied by pronounced changes in the compressional behavior of $Cu_2V_2O_7$. The $\beta'$, $\gamma'$, and $\gamma''$ phases exhibit different anisotropic compression mechanisms, as reflected in their distinct lattice-parameter compressibilities. The experimentally determined bulk moduli of 88(6), 94(6), and 103(6) GPa for $\beta'$, $\gamma'$, and $\gamma''$, respectively, indicate that these high-pressure polymorphs have larger compressional stiffness than the low-pressure phase ($B_0$ = 54(3) GPa). Ab initio calculations reproduce the main features of their compressional behavior and support the relative stability of the experimentally observed structures.

The present results demonstrate that $\beta$-$Cu_2V_2O_7$ exhibits a remarkably rich high-pressure polymorphism, with several structurally distinct phases occurring over a relatively modest pressure range. The comparison with previous high-pressure measurements further emphasizes the importance of experimental conditions in determining the observed structural pathway. The present data suggests that X-ray irradiation conditions might influence the structural sequence. Further experiments combining different pressure-transmitting media, X-ray beam conditions, and complementary structural measurements would be valuable for resolving the origin of the different transformation pathways.

Overall, our results provide a detailed structural description of the high-pressure polymorphism of $\beta$-$Cu_2V_2O_7$ and demonstrate the pronounced changes in its structural and compressional properties associated with pressure-induced phase transformations.

## ASSOCIATED CONTENT

### Supporting Information

One file containing crystallographic data, data collection details, reciprocal-space images, and structure refinement parameters for all structures, together with calculated phonon dispersions, elastic constants, and DFT calculation convergence tests (PDF).

## Accession Codes

Deposition Numbers 2576395, 2576401–2576406, 2576408–2576412, 2576414, 2576416–2576418, 2576428, and 2576429 contain the crystallographic data for this paper. They can be obtained free of charge via CCDC.

## Author Contributions

B,D.B.N: Formal Analysis, Investigation, and Writing – review & editing, G.G.: Formal Analysis, Investigation, and Writing – review & editing, J.E.F.S.R.: Formal Analysis, Investigation, and Writing – review & editing, R.T.: Conceptualization, Validation, and Writing – review & editing, A.M.; Investigation, Funding Acquisition, and Writing – review & editing, and D.E.: Conceptualization, Funding Acquisition, Methodology, Supervision, Writing – original draft, and Writing – review & editing. All authors have given approval to the final version of the manuscript.

## Funding

The authors acknowledge the financial support from the Spanish Ministerio de Ciencia, Innovación y Universidades, MCIU, (10.13039/501100011033) under grant PID2022-138076NB-C41/C44.

## Notes

The authors declare no competing financial interest.

## Acknowledgments

The authors thank ESRF for providing beamtime for the experiments. B.D.B.N. acknowledges Generalitat Valenciana for the predoctoral contract CIGRIS/2022/202, as well as for the financial support for the research stay CIBEFP/2026/046 at the European Synchrotron Radiation Facility (ESRF).

# Supporting Information

# Complex Structural Evolution and Compressibility of $\beta$-$Cu_2V_2O_7$ under Pressure

Benedito Donizeti Botan-Neto[1], Gaston Garbarino[2], João Elias Figueiredo Soares Rodrigues[2], Robin Turnbull[1], Alfonso Muñoz[3], and Daniel Errandonea[1.*]

[1]Departamento de Física Aplicada-ICMUV, Universitat de València, MALTA Consolider Team, 46100 Valencia, Spain

[2]European Synchrotron Radiation Facility, Grenoble 38043, France

[3]Departamento de Física, MALTA Consolider Team, Universidad de La Laguna, E-38200 San Cristóbal de La Laguna, Tenerife, Spain

*Corresponding author: daniel.errandonea@uv.es

**Table S1 –** Crystal data, data collection details, and structure refinement parameters for $\beta$-$Cu_2V_2O_7$ ($C2/c$).

| **Pressure (GPa)** | $10^{-4}$ | 0.2(1) |
| --- | --- | --- |
| **Crystal Data** | | |
| **CCDC Number** | 2576428 | 2576429 |
| **Empirical Formula** | $Cu_2V_2O_7$ | |
| **Formula Weight [$g.mol^{-1}$]** | 340.96 | |
| **Crystal System** | Monoclinic | |
| **Space Group (Number)** | $C2/c\ (15)$ | |
| ***a* [Å]** | 7.6807(2) | 7.6568(2) |
| ***b* [Å]** | 8.0438(3) | 8.0422(2) |
| ***c* [Å]** | 10.1114(3) | 10.1050(2) |
| **β [°]** | 110.304(3) | 110.301(2) |
| **Volume [$Å^3$]** | 585.89(3) | 583.59(3) |
| **Z** | 4 | |
| **$\rho_{calc}$ [$g.cm^{-3}$]** | 3.865 | 3.881 |
| **Data Collection** | | |
| **F(000)** | 640 | |
| **Crystal Size [$\mu m^3$]** | 30 × 30 × 20 | |
| **Radiation** | Synchrotron (λ = 0.4097) | |
| **2θ Range [°]** | 4.376 to 33.816 | 4.384 to 33.966 |
| **Index Ranges** | -10 ≤ h ≤ 9<br>-9 ≤ k ≤ 9<br>-12 ≤ l ≤ 13 | -9 ≤ h ≤ 10<br>-9 ≤ k ≤ 9<br>-13 ≤ l ≤ 13 |
| **Reflections Collected** | 643 | 860 |
| **Independent Reflections** | 427 | 542 |
| **Crystal Structure Refinement** | | |
| **Data/Restraints/Parameters** | 427/0/51 | 542/0/51 |
| **Goodness-of-Fit on $F^2$** | 1.090 | 1.073 |
| **Final R Indexes [I ≥ 2σ(I)]** | $R_1$ = 0.0300<br>$wR_2$ = 0.0779 | $R_1$ = 0.0312<br>$wR_2$ = 0.0880 |
| **Final R Indexes [All Data]** | $R_1$ = 0.0302<br>$wR_2$ = 0.0784 | $R_1$ = 0.0315<br>$wR_2$ = 0.0882 |
| **$\Delta\rho_{max}$/ $\Delta\rho_{min}$ [$eÅ^{-3}$]** | 0.66/-0.60 | 0.59/-0.70 |

**Table S2 –** Crystal data, data collection details, and structure refinement parameters for $\beta'$-$Cu_2V_2O_7$ ($C2/m$).

| **Pressure (GPa)** | 0.3(1) | 0.5(1) | 1.1(1) | 1.6(1) |
| --- | --- | --- | --- | --- |
| **Crystal Data** | | | | |
| **CCDC Number** | 2576395 | 2576402 | 2576403 | 2576404 |
| **Empirical Formula** | $Cu_2V_2O_7$ | | | |
| **Formula Weight [$g.mol^{-1}$]** | 340.96 | | | |
| **Crystal System** | Monoclinic | | | |
| **Space Group (Number)** | $C2/m\ (12)$ | | | |
| ***a* [Å]** | 10.1098(2) | 10.1048(2) | 10.0932(2) | 10.0843(2) |
| ***b* [Å]** | 8.2735(2) | 8.2668(2) | 8.2526(2) | 8.2411(2) |
| ***c* [Å]** | 9.6393(2) | 9.6287(2) | 9.60330(10) | 9.5835(2) |
| **β [°]** | 98.719(2) | 98.712(2) | 98.690(2) | 98.674(2) |
| **Volume [$Å^3$]** | 796.95(3) | 795.05(3) | 790.73(3) | 787.33(3) |
| **Z** | 6 | | | |
| **$\rho_{calc}$ [$g.cm^{-3}$]** | 4.263 | 4.273 | 4.296 | 4.315 |
| **Data Collection** | | | | |
| **F(000)** | 960 | | | |
| **Crystal Size [$μm^3$]** | 30 × 30 × 20 | | | |
| **Radiation** | Synchrotron (λ = 0.4097) | | | |
| **2θ Range [°]** | 3.684 to 33.996 | 3.686 to 34.03 | 3.692 to 34.028 | 4.248 to 34.01 |
| **Index Ranges** | -13 ≤ h ≤ 13<br>-10 ≤ k ≤ 10<br>-13 ≤ l ≤ 12 | -13 ≤ h ≤ 13<br>-10 ≤ k ≤ 10<br>-12 ≤ l ≤ 13 | -13 ≤ h ≤ 13<br>-10 ≤ k ≤ 10<br>-13 ≤ l ≤ 12 | -13 ≤ h ≤ 13<br>-10 ≤ k ≤ 10<br>-12 ≤ l ≤ 13 |
| **Reflections Collected** | 1213 | 1207 | 1215 | 1163 |
| **Independent Reflections** | 778 | 776 | 776 | 755 |
| **Crystal Structure Refinement** | | | | |
| **Data/Restraints/Parameters** | 778/0/85 | 776/0/88 | 776/0/88 | 755/0/88 |
| **Goodness-of-Fit on $F^2$** | 1.064 | 1.061 | 1.101 | 1.096 |
| **Final R Indexes [I ≥ 2σ(I)]** | $R_1$ = 0.0701<br>$wR_2$ = 0.1846 | $R_1$ = 0.0725<br>$wR_2$ = 0.1948 | $R_1$ = 0.0608<br>$wR_2$ = 0.1603 | $R_1$ = 0.0593<br>$wR_2$ = 0.1570 |
| **Final R Indexes [All Data]** | $R_1$ = 0.0714<br>$wR_2$ = 0.1874 | $R_1$ = 0.0742<br>$wR_2$ = 0.1987 | $R_1$ = 0.0620<br>$wR_2$ = 0.1629 | $R_1$ = 0.0604<br>$wR_2$ = 0.1598 |
| **$\Delta\rho_{max}$/ $\Delta\rho_{min}$ [$eÅ^{-3}$]** | 3.34/-1.95 | 3.68/-2.45 | 3.43/-1.63 | 3.16/-1.48 |

**Table S2 (cont.) –** Crystal data, data collection details, and structure refinement parameters for $\beta'$-$Cu_2V_2O_7$ (*C2/m*).

| **Pressure (GPa)** | 2.2(1) | 2.7(1) |
|---|---|---|
| **Crystal Data** | | |
| **CCDC Number** | 2576401 | 2576405 |
| **Empirical Formula** | $Cu_2V_2O_7$ | |
| **Formula Weight [$g.mol^{-1}$]** | 340.96 | |
| **Crystal System** | Monoclinic | |
| **Space Group (Number)** | $C2/m\ (12)$ | |
| ***a* [Å]** | 10.0715(2) | 10.0608(2) |
| ***b* [Å]** | 8.2269(2) | 8.2142(2) |
| ***c* [Å]** | 9.5590(2) | 9.5379(2) |
| **β [°]** | 98.653(2) | 98.638(2) |
| **Volume [$Å^3$]** | 783.02(3) | 779.28(3) |
| **Z** | 6 | |
| **$\rho_{calc}$ [$g.cm^{-3}$]** | 4.338 | 4.359 |
| **Data Collection** | | |
| **F(000)** | 960 | |
| **Crystal Size [$μm^3$]** | 30 × 30 × 20 | |
| **Radiation** | Synchrotron (λ = 0.4097) | |
| **2θ Range [°]** | 3.702 to 34.016 | 3.706 to 34.028 |
| **Index Ranges** | -13 ≤ h ≤ 13<br>-10 ≤ k ≤ 10<br>-12 ≤ l ≤ 13 | -13 ≤ h ≤ 13<br>-10 ≤ k ≤ 10<br>-12 ≤ l ≤ 13 |
| **Reflections Collected** | 1207 | 1200 |
| **Independent Reflections** | 767 | 763 |
| **Crystal Structure Refinement** | | |
| **Data/Restraints/Parameters** | 767/0/88 | 763/0/88 |
| **Goodness-of-Fit on $F^2$** | 1.069 | 1.064 |
| **Final R Indexes [I ≥ 2σ(I)]** | $R_1$ = 0.0591<br>$wR_2$ = 0.1550 | $R_1$ = 0.0568<br>$wR_2$ = 0.1525 |
| **Final R Indexes [All Data]** | $R_1$ = 0.0604<br>$wR_2$ = 0.1583 | $R_1$ = 0.0580<br>$wR_2$ = 0.1561 |
| **$\Delta\rho_{max}$/ $\Delta\rho_{min}$ [$eÅ^{-3}$]** | 3.37/-1.51 | 3.23/-1.44 |

**Table S3 –** Crystal data, data collection details, and structure refinement parameters for $\gamma'$-$Cu_2V_2O_7$ ($P\bar{1}$).

| **Pressure (GPa)** | 3.3(1) | 4.1(1) | 4.8(1) | 5.6(1) |
| --- | --- | --- | --- | --- |
| **Crystal Data** | | | | |
| **CCDC Number** | 2576406 | 2576408 | 2576409 | 2576410 |
| **Empirical Formula** | $Cu_2V_2O_7$ | | | |
| **Formula Weight [$g.mol^{-1}$]** | 340.96 | | | |
| **Crystal System** | Triclinic | | | |
| **Space Group (Number)** | $P\bar{1}$ (2) | | | |
| ***a* [Å]** | 4.9286(3) | 4.9169(3) | 4.9065(3) | 4.8939(3) |
| ***b* [Å]** | 4.9604(2) | 4.9506(2) | 4.9438(2) | 4.9368(2) |
| ***c* [Å]** | 10.359(3) | 10.318(2) | 10.277(2) | 10.222(3) |
| ***α* [°]** | 101.985(11) | 101.805(9) | 101.646(9) | 101.401(10) |
| **β [°]** | 97.963(12) | 97.954(10) | 97.937(10) | 97.892(11) |
| **γ [°]** | 98.371(5) | 98.428(4) | 98.546(4) | 98.699(5) |
| **Volume [$Å^3$]** | 241.34(8) | 239.49(6) | 237.78(6) | 235.72(6) |
| **Z** | 2 | | | |
| **$\rho_{calc}$ [$g.cm^{-3}$]** | 4.692 | 4.728 | 4.762 | 4.804 |
| **Data Collection** | | | | |
| **F(000)** | 320 | | | |
| **Crystal Size [$μm^3$]** | 30 × 30 × 20 | | | |
| **Radiation** | Synchrotron (λ = 0.4097) | | | |
| **2θ Range [°]** | 4.89 to 34.01 | 4.902 to 34.026 | 4.914 to 34.026 | 4.928 to 33.892 |
| **Index Ranges** | -7 ≤ h ≤ 7<br>-6 ≤ k ≤ 7<br>-9 ≤ l ≤ 9 | -7 ≤ h ≤ 7<br>-6 ≤ k ≤ 7<br>-9 ≤ l ≤ 9 | -7 ≤ h ≤ 7<br>-6 ≤ k ≤ 7<br>-9 ≤ l ≤ 9 | -6 ≤ h ≤ 6<br>-6 ≤ k ≤ 7<br>-9 ≤ l ≤ 9 |
| **Reflections Collected** | 674 | 686 | 690 | 678 |
| **Independent Reflections** | 446 | 449 | 456 | 444 |
| **Crystal Structure Refinement** | | | | |
| **Data/Restraints/Parameters** | 446/0/65 | 449/0/65 | 456/0/65 | 444/0/60 |
| **Goodness-of-Fit on $F^2$** | 1.083 | 1.110 | 1.128 | 1.085 |
| **Final R Indexes [I ≥ 2σ(I)]** | $R_1$ = 0.0309<br>$wR_2$ = 0.0849 | $R_1$ = 0.0345<br>$wR_2$ = 0.0994 | $R_1$ = 0.0454<br>$wR_2$ = 0.1264 | $R_1$ = 0.0501<br>$wR_2$ = 0.1485 |
| **Final R Indexes [All Data]** | $R_1$ = 0.0312<br>$wR_2$ = 0.0855 | $R_1$ = 0.0349<br>$wR_2$ = 0.0998 | $R_1$ = 0.0461<br>$wR_2$ = 0.1272 | $R_1$ = 0.0511<br>$wR_2$ = 0.1494 |
| **$\Delta\rho_{max}$/ $\Delta\rho_{min}$ [$eÅ^{-3}$]** | 0.58/-0.63 | 0.58/-0.81 | 0.82/-0.81 | 1.37/-1.29 |

**Table S3 (cont.) –** Crystal data, data collection details, and structure refinement parameters for $\gamma$’-$Cu_2V_2O_7$ ($P\bar{1}$).

| **Pressure (GPa)** | 6.5(1) | 7.4(1) |
| --- | --- | --- |
| **Crystal Data** | | |
| **CCDC Number** | 2576411 | 2576412 |
| **Empirical Formula** | $Cu_2V_2O_7$ | |
| **Formula Weight [$g.mol^{-1}$]** | 340.96 | |
| **Crystal System** | Triclinic | |
| **Space Group (Number)** | $P\bar{1}$ (2) | |
| ***a* [Å]** | 4.8801(3) | 4.8666(3) |
| ***b* [Å]** | 4.9322(2) | 4.9283(2) |
| ***c* [Å]** | 10.167(3) | 10.115(2) |
| **$\alpha$ [°]** | 101.111(10) | 100.837(9) |
| **$\beta$ [°]** | 97.820(12) | 97.743(10) |
| **$\gamma$ [°]** | 98.916(5) | 99.163(4) |
| **Volume [$Å^3$]** | 233.73(7) | 231.82(6) |
| **Z** | 2 | |
| **$\rho_{calc}$ [$g.cm^{-3}$]** | 4.845 | 4.885 |
| **Data Collection** | | |
| **F(000)** | 320 | |
| **Crystal Size [$\mu m^3$]** | 30 × 30 × 20 | |
| **Radiation** | Synchrotron ($\lambda = 0.4097$) | |
| **$2\theta$ Range [°]** | 4.944 to 34.026 | 5.13 to 34.006 |
| **Index Ranges** | $-6 \leq h \leq 6$<br>$-6 \leq k \leq 7$<br>$-9 \leq l \leq 8$ | $-6 \leq h \leq 6$<br>$-6 \leq k \leq 7$<br>$-9 \leq l \leq 8$ |
| **Reflections Collected** | 674 | 628 |
| **Independent Reflections** | 450 | 411 |
| **Crystal Structure Refinement** | | |
| **Data/Restraints/Parameters** | 450/0/65 | 411/0/65 |
| **Goodness-of-Fit on $F^2$** | 1.124 | 1.148 |
| **Final R Indexes [$I \geq 2\sigma(I)$]** | $R_1 = 0.0454$<br>$wR_2 = 0.1318$ | $R_1 = 0.0551$<br>$wR_2 = 0.1716$ |
| **Final R Indexes [All Data]** | $R_1 = 0.0463$<br>$wR_2 = 0.1328$ | $R_1 = 0.0561$<br>$wR_2 = 0.1737$ |
| **$\Delta\rho_{max}$/ $\Delta\rho_{min}$ [$eÅ^{-3}$]** | 1.04/-0.74 | 1.00/-0.95 |

**Table S4 –** Crystal data, data collection details, and structure refinement parameters for $\gamma''$-$Cu_2V_2O_7$ ($P\bar{1}$).

| **Pressure (GPa)** | 8.4(1) | 9.3(1) | 10.6(1) | 12.6(1) |
| --- | --- | --- | --- | --- |
| **Crystal Data** | | | | |
| **CCDC Number** | 2576414 | 2576416 | 2576417 | 2576418 |
| **Empirical Formula** | $Cu_2V_2O_7$ | | | |
| **Formula Weight [$g.mol^{-1}$]** | 340.96 | | | |
| **Crystal System** | Triclinic | | | |
| **Space Group (Number)** | $P\bar{1}$ (2) | | | |
| ***a* [Å]** | 4.8308(2) | 4.8211(3) | 4.8069(2) | 4.7886(3) |
| ***b* [Å]** | 5.0412(2) | 5.0304(3) | 5.0154(2) | 4.9939(2) |
| ***c* [Å]** | 9.821(2) | 9.792(2) | 9.757(2) | 9.706(2) |
| ***α* [°]** | 97.147(9) | 97.148(10) | 97.172(9) | 97.199(9) |
| **β [°]** | 99.406(9) | 99.455(10) | 99.485(9) | 99.533(10) |
| **γ [°]** | 100.995(4) | 100.962(4) | 100.939(4) | 100.910(4) |
| **Volume [$Å^3$]** | 228.61(5) | 226.98(6) | 224.81(5) | 221.81(5) |
| **Z** | 2 | | | |
| **$\rho_{calc}$ [$g.cm^{-3}$]** | 4.953 | 4.989 | 5.037 | 5.105 |
| **Data Collection** | | | | |
| **F(000)** | 320 | | | |
| **Crystal Size [$μm^3$]** | 30 × 30 × 20 | | | |
| **Radiation** | Synchrotron (λ = 0.4097) | | | |
| **2θ Range [°]** | 5.046 to 33.994 | 5.056 to 34.01 | 5.072 to 33.998 | 5.092 to 34.01 |
| **Index Ranges** | -6 ≤ h ≤ 6<br>-6 ≤ k ≤ 7<br>-8 ≤ l ≤ 8 | -6 ≤ h ≤ 6<br>-6 ≤ k ≤ 7<br>-8 ≤ l ≤ 8 | -6 ≤ h ≤ 6<br>-6 ≤ k ≤ 7<br>-8 ≤ l ≤ 8 | -6 ≤ h ≤ 6<br>-6 ≤ k ≤ 7<br>-8 ≤ l ≤ 8 |
| **Reflections Collected** | 664 | 659 | 644 | 647 |
| **Independent Reflections** | 436 | 435 | 425 | 425 |
| **Crystal Structure Refinement** | | | | |
| **Data/Restraints/Parameters** | 436/0/65 | 435/0/65 | 425/0/65 | 425/0/65 |
| **Goodness-of-Fit on $F^2$** | 1.143 | 1.187 | 1.142 | 1.160 |
| **Final R Indexes [I ≥ 2σ(I)]** | $R_1$ = 0.0326<br>$wR_2$ = 0.0962 | $R_1$ = 0.0361<br>$wR_2$ = 0.1098 | $R_1$ = 0.0412<br>$wR_2$ = 0.1247 | $R_1$ = 0.0305<br>$wR_2$ = 0.0932 |
| **Final R Indexes [All Data]** | $R_1$ = 0.0334<br>$wR_2$ = 0.0976 | $R_1$ = 0.0367<br>$wR_2$ = 0.1114 | $R_1$ = 0.0420<br>$wR_2$ = 0.1267 | $R_1$ = 0.0310<br>$wR_2$ = 0.0939 |
| **$\Delta\rho_{max}$/ $\Delta\rho_{min}$ [$eÅ^{-3}$]** | 0.59/-0.51 | 0.57/-0.57 | 0.66/-0.71 | 0.52/-0.42 |

**Table S4 –** Elastic constants for $\beta'$-$Cu_2V_2O_7$ ($C2/m$) calculated at 1.8 GPa (top) and 5.4 GPa (bottom). At both pressures the generalized Born criteria are satisfied showing that the structure is mechanically stable and that the phase transition at 3.3 GPa is not driven by a mechanical instability.

| | | | | | | |
|---|---|---|---|---|---|---|
| $C_{ij}$ at 1.8 GPa given in GPa. | | | | | | |
| $C_{11}$ = 188.7 | $C_{12}$ = 101.8 | $C_{13}$ = 85.99 | $C_{15}$ = 11.52 | $C_{22}$ = 188.0 | $C_{23}$ = 69.42 | $C_{25}$ = 8.22 |
| $C_{33}$ = 147.7 | $C_{35}$ = 0.89 | $C_{44}$ = 35.10 | $C_{46}$ = 1.05 | $C_{55}$ = 41.12 | $C_{66}$ = 56.08 | |
| $C_{ij}$ at 5.4 GPa given in GPa. | | | | | | |
| $C_{11}$ = 195.7 | $C_{12}$ = 119.1 | $C_{13}$ = 108.4 | $C_{15}$ = 12.29 | $C_{22}$ = 199.6 | $C_{23}$ = 90.23 | $C_{25}$ = 10.44 |
| $C_{33}$ = 174.5 | $C_{35}$ = 1.19 | $C_{44}$ = 20.84 | $C_{46}$ = 0.01 | $C_{55}$ = 38.64 | $C_{66}$ = 51.71 | |

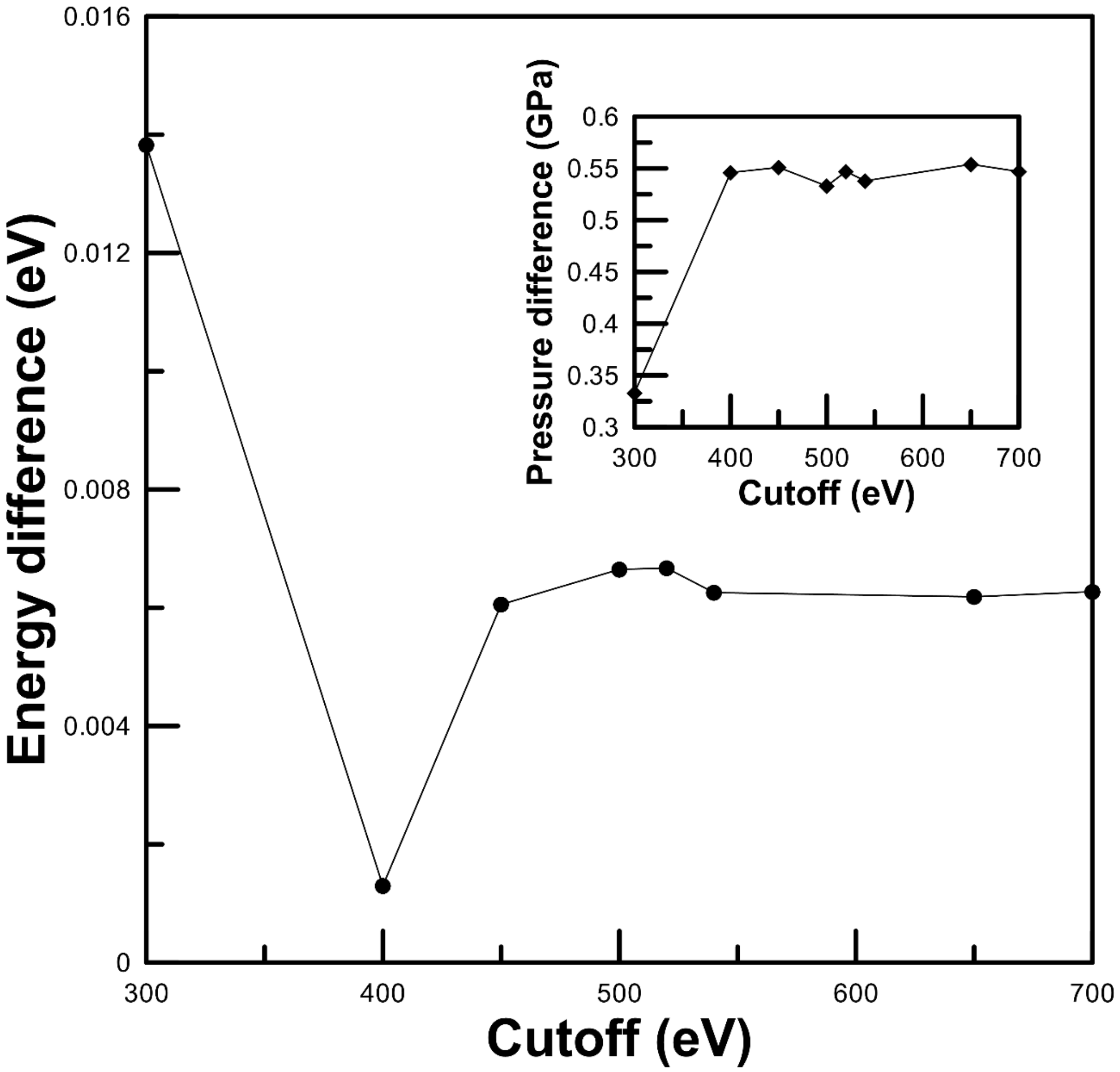

**Figure S1 –** Plane-wave cutoff convergence assessed by examining the total-energy differences between consecutive volumes as a function of the plane-wave cutoff energy. This criterion was adopted because the equation-of-state properties are determined by the relative variation of the total energy with volume, rather than by its absolute value. The inset shows the pressure difference. Convergence is achieved at 540 eV.

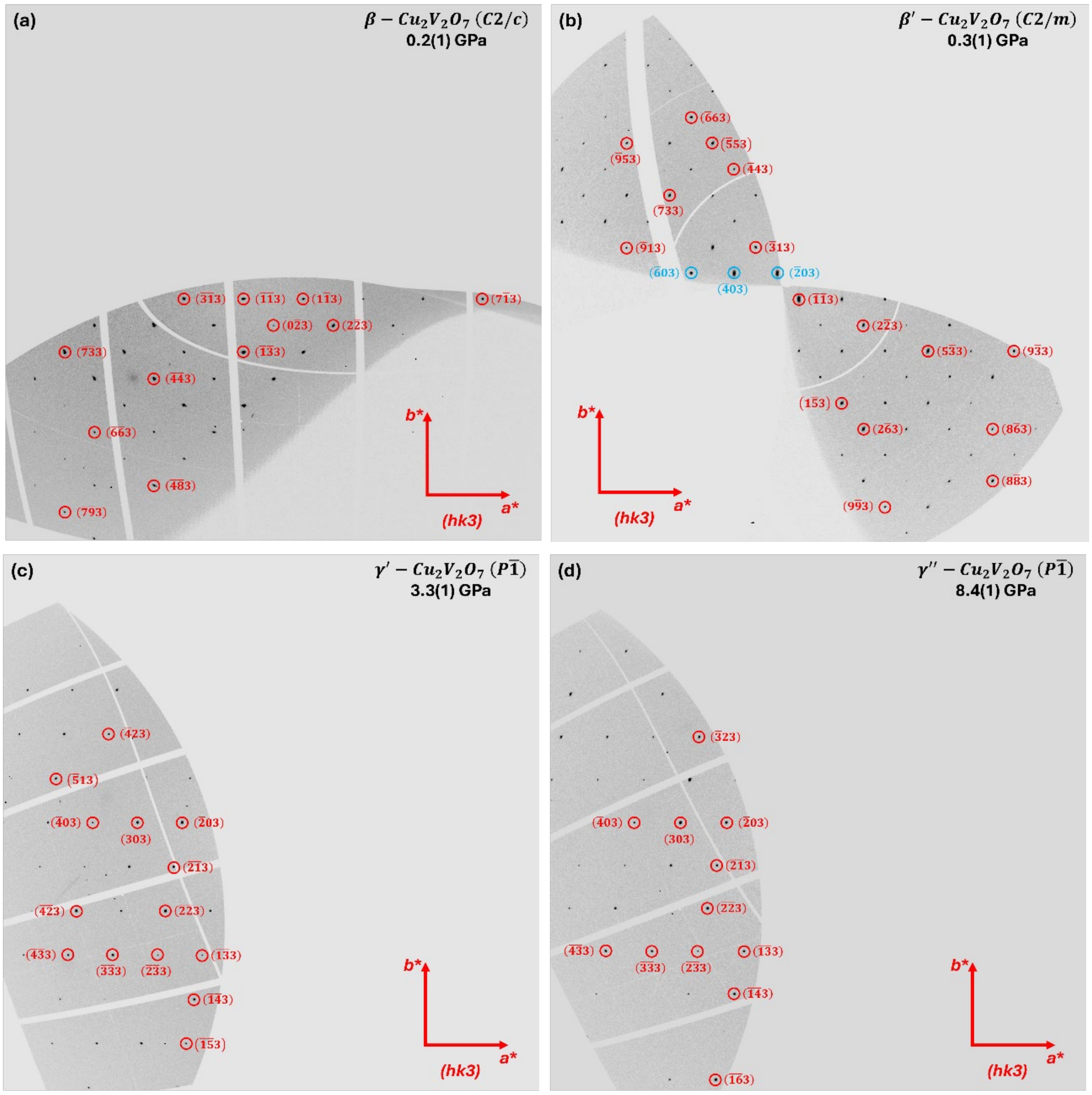

**Figure S2 –** Reconstructed reciprocal-space precession images of the (hk3) plane of $Cu_2V_2O_7$ at (a) 0.2(1) GPa, (b) 0.3(1) GPa, (c) 3.3(1) GPa, and (d) 8.4(1) GPa. Selected reflections are highlighted by red circles and labeled with their corresponding Miller indices. Reflections highlighted in light blue are relevant for distinguishing between the *C2/c* and *C2/m* space groups. For ($h0l$) reflections, C2/c requires $h, l = 2n$, whereas *C2/m* requires only $h = 2n$. Consequently, reflections with odd $l$ are systematically absent in *C2/c* but allowed in *C2/m*.

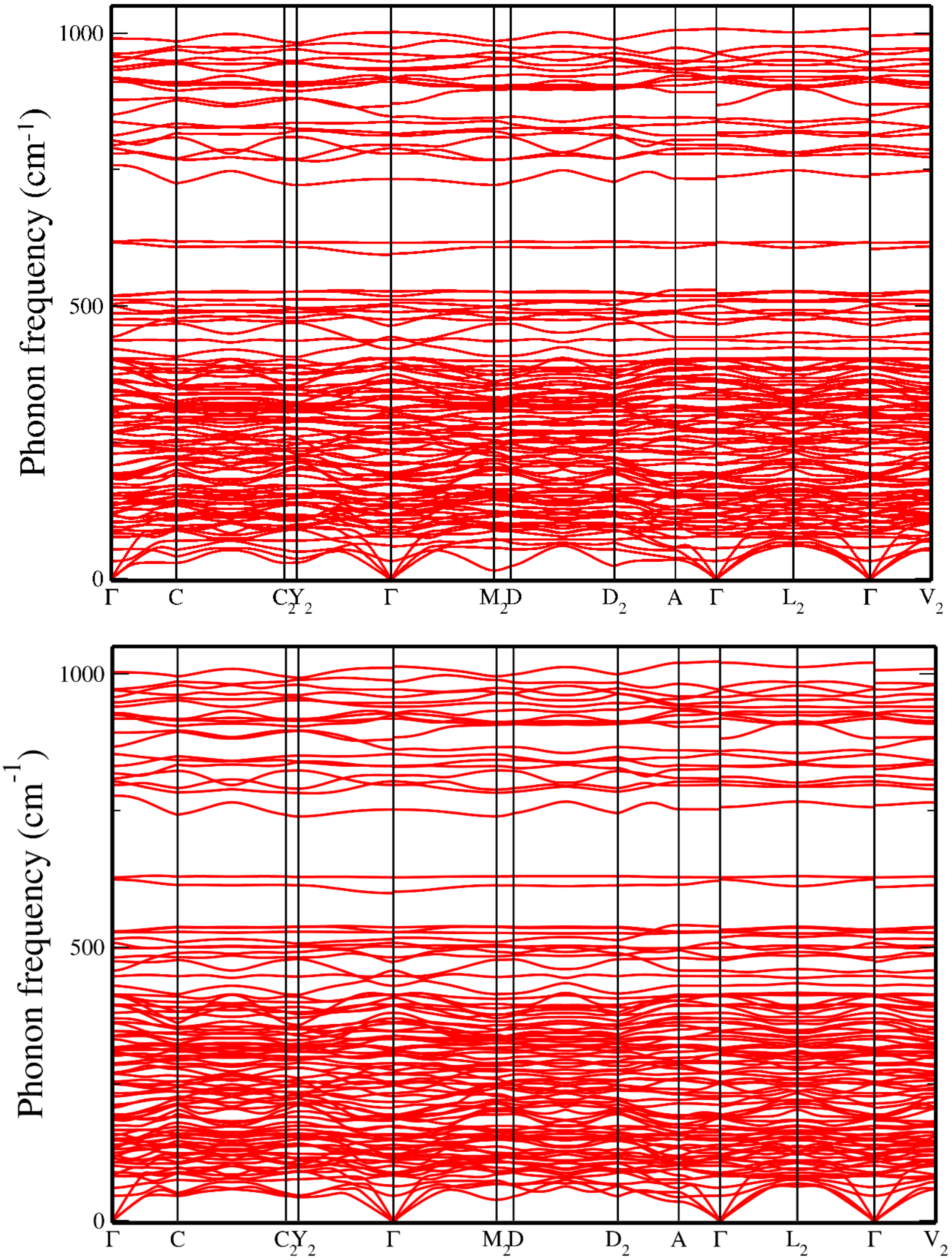

**Figure S3 –** Phonon dispersion calculated for $\beta'$-$Cu_2V_2O_7$ ($C2/m$) at 3 GPa (top) and at 5.4 GPa (bottom). The structure is dynamically stable at both pressures. The phase transition at 3.3 GPa is not linked to dynamical instability.